\documentclass[11pt,a4paper]{article}
\usepackage[utf8]{inputenc}
\usepackage[T1]{fontenc}
\usepackage{lmodern}
\usepackage{amsmath,amssymb,amsthm,tikz}
\usepackage{enumitem}
\usepackage[margin=1.1in]{geometry}
\usepackage[expansion=false]{microtype}
\usepackage{xcolor}
\definecolor{lk}{rgb}{0,0,0.55}
\usepackage[colorlinks=true,linkcolor=lk,citecolor=lk,urlcolor=lk]{hyperref}

\newcommand{\ilan}[1]{{\color{blue} \textbf{ilan:} #1}}
\newcommand{\ignore}[1]{}

\newcommand{\bx}{\mathsf{box}}
\newcommand{\den}{\mathsf{den}}
\newcommand{\St}{\mathrm{St}}
\newcommand{\Lay}{L}
\newcommand{\R}{\mathbb{R}}
\newcommand{\N}{\mathbb{N}}
\newcommand{\Sk}[1]{\mathcal{S}_{#1}}
\newcommand{\kap}{\kappa(k)}
\newcommand{\AlgTest}{\mathsf{AlgTest}}
\newcommand{\Layering}{\mathsf{Layering}}
\newcommand{\Gridding}{\mathsf{Gridding}}
\newcommand{\HGridding}{\mathsf{HGridding}}
\newcommand{\Probe}{\mathsf{Success\mbox{-}Test}}
\newcommand{\Cols}{\mathsf{Cols}}
\newcommand{\Rows}{\mathsf{Rows}}
\newcommand{\Ddist}{\mathrm{Ddist}}
\newcommand{\Hdist}{\mathrm{Hdist}}

\newcommand{\Ot}{\tilde{O}}
\newcommand{\eps}{\varepsilon}
\newcommand{\whp}{w.h.p.}
\newcommand{\calA}{\mathcal{A}}
\newcommand{\calC}{\mathcal{C}}

\newcommand{\calL}{\mathcal{L}}
\newcommand{\calS}{\mathcal{S}}
\newcommand{\calM}{\mathcal{M}}
\newcommand{\calP}{\mathcal{P}}
\newcommand{\calF}{\mathcal{F}}
\newcommand{\calQ}{\mathcal{Q}}

\newcommand{\calO}{\mathcal{O}}
\newcommand{\calE}{\mathcal{E}}
\DeclareMathOperator{\Loss}{Loss}

\theoremstyle{plain}
\newtheorem{theorem}{Theorem}[section]
\newtheorem{lemma}[theorem]{Lemma}
\newtheorem{claim}[theorem]{Claim}

\newtheorem{observation}[theorem]{Observation}

\theoremstyle{definition}
\newtheorem{definition}[theorem]{Definition}
\newtheorem{remark}[theorem]{Remark}

\newcounter{algorithm}
\newenvironment{algorithmbox}[1]{%
  \refstepcounter{algorithm}%
  \par\medskip\noindent\begin{minipage}{\textwidth}\hrule\smallskip
  \noindent\textbf{Algorithm \thealgorithm} \ #1\par\smallskip\hrule\smallskip
  \begin{enumerate}[label=\textbf{\arabic*:},leftmargin=2.2em,itemsep=2pt]}%
  {\end{enumerate}\smallskip\hrule\end{minipage}\par\medskip}
\title{\textbf{Polylogarithmic Query Complexity for Testing Pattern Freeness}
}

\author{Ilan Newman%
	\thanks{Department of Computer Science, University of Haifa, Israel (email: \texttt{ilan@cs.haifa.ac.il})} 
	\and
	{Nithin Varma%
	\thanks{Department of Mathematics and Computer Science, University of Cologne, Germany. (email: \texttt{varma@cs.uni-koeln.de}).}}
}

\date{\today}

\begin{document}

\maketitle

\begin{abstract}
For a permutation $\pi:[k]\to[k]$, a function $f:[n]\to\R$ contains a $\pi$-appearance if there exist $1\le i_1<\dots<i_k\le n$ such that for all $s,t\in[k]$, $f(i_s)<f(i_t)$ if and only if $\pi(s)<\pi(t)$. Newman, Rabinovich,
Rajendraprasad and Sohler~\cite{NRRS19} studied the problem of testing $\pi$-freeness and showed
that for $k=3$ there is a $\mathrm{polylog}(n)$-query tester, but left open whether a
polylog-query tester exists for $k \geq 4$. Newman and Varma~\cite{NV24}
gave an adaptive one-sided error $\eps$-tester for $\pi$-freeness with
query complexity
 $n^{o(1)}$ 
and conjectured that $\mathrm{polylog}\,n$
queries suffice. We use  the methods of \cite{NV24}, with a
suitable choice of parameters and a refined analysis, and prove the
conjecture: for every constant $k$, $\pi\in\Sk{k}$ and $\eps\in(0,1)$,
there is a one-sided error $\eps$-tester for $\pi$-freeness with query
complexity $(\log n/\eps)^{O(k^2)}$. 
\end{abstract}


\section{Introduction}\label{sec:intro}

Given a permutation $\pi:[k]\to[k]$, a function $f:[n]\to\R$ contains
a \emph{$\pi$-appearance} if there exist $1\le i_1<i_2<\dots<i_k\le n$
such that for all $s,t\in[k]$, $f(i_s)<f(i_t)$ if and only if
$\pi(s)<\pi(t)$. The function is \emph{$\pi$-free} if it has no
$\pi$-appearance. For $\eps\in(0,1)$, an $\eps$-tester for
$\pi$-freeness accepts every $\pi$-free function and rejects, with
probability at least $2/3$, every function that differs from every
$\pi$-free function on at least $\eps n$ values; the tester has
one-sided error if it accepts $\pi$-free functions with probability
$1$, and it is adaptive if its queries may depend on earlier answers.

Testing $\pi$-freeness generalizes monotonicity testing (the case
$\pi=(2,1)$), for which $\Theta(\log n)$ queries are necessary and
sufficient~\cite{EKK+00,Fischer04}. Newman, Rabinovich, Rajendraprasad and
Sohler~\cite{NRRS19} introduced the general problem and showed that
for $k=3$ there is a $\mathrm{polylog}(n)$-query tester. Ben-Eliezer
and Canonne~\cite{BC18} gave a nonadaptive
$O_{k,\eps}(n^{1-1/(k-1)})$-query tester and showed it to be optimal
among nonadaptive testers. Subsequently,
Newman and Varma~\cite{NV24} gave an adaptive one-sided error tester
of query complexity
\[
\Ot\Big(\big(\tfrac{k}{\eps}\big)^{\Theta(\log\log n)}\, n^{k/\log\log\log n}\Big),
\]
providing the first $n^{o(1)}$ bound for every constant $k$, and conjectured that
the true complexity is $\mathrm{polylog}\,n$ for every constant $k$
\cite[Section~1.3]{NV24}. In this note we prove the conjecture.

\subsection{Our result}

\begin{theorem}\label{thm:main}
Let $k\in\N$, $\pi\in\Sk{k}$ and $\eps\in(0,1)$. There is an adaptive
one-sided error $\eps$-tester for $\pi$-freeness of functions
$f:[n]\to\R$ with query complexity
\[
 \Big(\frac{k\,\kap\,\log n}{\eps}\Big)^{O(k^2)} ,
\]
where $\kap$ is the Marcus--Tardos constant for permutations of length $k$. 
\end{theorem}

The tester is obtained from the algorithm of \cite{NV24} by a sequence
of modifications that are individually modest but together remove the
source of the superpolylogarithmic bound: the recursion of \cite{NV24}
loses a constant factor in the distance parameter at every level of
its gridding, and with polylogarithmically many levels this loss
is unaffordable. We keep the notation and, as far as possible, the
structure of the proof in \cite[Section~5]{NV24}.

\subsection{Organization}
Section~\ref{sec:prelim} sets up the notation, following
\cite{NV24}. Section~\ref{sec:nutshell} describes the approach
informally, and Section~\ref{sec:techniques} discusses the
modifications with respect to \cite{NV24}. Section~\ref{sec:hgrid}
defines the hierarchical grid and proves its sampling guarantees; it
ends with an informal $\tilde O(\sqrt n)$ algorithm that illustrates
the role of the grid. Section~\ref{sec:flags} contains the local
Marcus--Tardos checks and the global bound on the mass lost by the
gridding. Section~\ref{sec:search} defines instances and their support,
proves the one-time normalization, and gives the algorithm
$\AlgTest_\pi$.  
Section~\ref{sec:query} bounds the query
complexity and concludes the proof of Theorem~\ref{thm:main}. 

\section{Preliminaries and notation}\label{sec:prelim}

For a function $f:[n]\to\R$, $R(f)$ denotes its image; elements of
$[n]$ are \emph{indices} and elements of $R(f)$ are \emph{values}. For
$S\subseteq[n]$, $f|_S$ is the restriction of $f$ to $S$. An event
occurs \emph{with high probability} (\whp) if its probability is at
least $1-n^{-\log n}$. Logarithms are natural unless the base is
written.

We write $\Sk{k}$ for the set of permutations of $[k]$ and view
$\pi=(a_1,\dots,a_k)\in\Sk{k}$ as the function $\pi(i)=a_i$, $i\in[k]$;
$a_i$ is the $i$-th value of $\pi$. Following
\cite[Section~5]{NV24}, for a $\nu$-appearance $(i_1,\dots,i_r)$ of
$\nu\in\Sk{r}$ we call the point $(i_j,f(i_j))$ the \emph{$j$-th leg}
of the appearance, $j\in[r]$. For a set $S\subseteq[k]$ of legs of
$\pi$ we denote by $\pi|_S\in\Sk{|S|}$ the pattern that is
order-isomorphic to the restriction of $\pi$ to $S$; a
$\pi$-appearance restricted to the legs in $S$ is a
$\pi|_S$-appearance.

\subsection{Distance and matchings}
The deletion distance $\Ddist_\pi(f)$ and the Hamming distance
$\Hdist_\pi(f)$ of $f$ from $\pi$-freeness are defined as in
\cite[Definition~2.1]{NV24}.

\begin{definition}[Deletion and Hamming distance]
Let $f: [n] \to \R$. The deletion distance of $f$ from being $\pi$-free
is $\Ddist_{\pi}(f) = \min \{|S|: ~ S \subseteq [n], ~
f|_{[n]\setminus S} ~ \mbox{is } \pi\mbox{-free} \}$; namely, it is the
cardinality of the smallest set $S \subseteq [n]$ that intersects
every $\pi$-appearance in $f$. The Hamming distance of $f$ from being
$\pi$-free, $\Hdist_{\pi}(f)$, is the minimum of $\Hdist(f,f') = |\{i
\in [n]:~ f(i) \neq f'(i) \}|$ over all $\pi$-free functions $f': [n]
\to \R$.
\end{definition}
For $0 \leq \eps <1$ we say that $f$ is $\eps$-far from $\pi$-freeness
in deletion distance, or in Hamming distance, if the corresponding
distance is at least $\eps n$, and otherwise that $f$ is $\eps$-close
to $\pi$-freeness. The two distances coincide
\cite[Claim~2.2]{NV24}; the proof is easy and is omitted.

A \emph{matching} of $\pi$-appearances is a collection of
$\pi$-appearances that are pairwise disjoint as sets of indices. The
following is standard; it is also the basis of monotonicity testing.
\begin{claim}\label{claim:matching}
Let $\pi\in\Sk{k}$. If $f:[n]\to\R$ is $\eps$-far from being $\pi$-free, then there exists a matching of $\pi$-appearances of size at least $\eps n/k$.
\end{claim}

All our algorithms have one-sided error and reject only after finding
a $\pi$-appearance. We therefore assume throughout
the analysis that $f$ is $\eps$-far from $\pi$-free and fix a matching
$M$ as in Claim~\ref{claim:matching}; the analysis shows that the
algorithm finds a $\pi$-appearance \whp

\subsection{The grid of points and boxes}
The main tool, here and in \cite[Section~2.2]{NV24}, is the view of
$f$ as a \emph{grid of points}, approximated by grids of boxes of
various scales. We view $f$ as the grid $G_n$ of the $n$ points
$(i,f(i))$, $i\in[n]$. For $S\subseteq[n]$ and $I\subseteq R(f)$ (or
$I\subseteq\R$), $\bx(S,I)$ denotes the subgrid $S\times I$ together
with the points $\{(i,f(i)):i\in S,\ f(i)\in I\}$; the \emph{size} of
$\bx(S,I)$ is $|S|$, and its \emph{density} is
\[
\den(S,I)=\frac{|\{i\in S: f(i)\in I\}|}{|S|} .
\]
A box is nonempty if it contains at least one point. A collection
$\calL=\{I_1,\dots,I_{m}\}$ of pairwise disjoint value intervals
covering $I$ partitions $\bx(S,I)$ into \emph{layers} $\bx(S,I_j)$,
and a partition $\calS=\{S_1,\dots,S_{m}\}$ of $S$ into contiguous
index intervals partitions it into \emph{stripes} $\bx(S_i,I)$;
together they define a grid of boxes $\{\bx(S_i,I_j)\}$ isomorphic to
$[m]\times[m]$. For a box $B=\bx(S_i,I_j)$ in such a grid,
$\Lay(B)=\bx(S,I_j)$ is its layer and $\St(B)=\bx(S_i,I)$ is its
stripe; we also write $\St(B)$ for the index set $S_i$ when no
confusion arises. For layers, $\Lay<\Lay'$ if every value of $\Lay$ is
smaller than every value of $\Lay'$; for stripes, $\St<\St'$ if every
index of $\St$ is smaller than every index of $\St'$; and for boxes,
$B_1<B_2$ if $\Lay(B_1)<\Lay(B_2)$ and $\St(B_1)<\St(B_2)$.

A layer is \emph{single-valued} if it contains exactly one value of
$R(f)$ and \emph{multi-valued} otherwise. Two points of a
single-valued layer have equal values and therefore cannot both be
legs of one appearance; this is why single-valued layers are treated
separately throughout this article.

\subsection{Patterns within and across boxes}
A grid of boxes $G$ \emph{contains} $\pi\in\Sk{k}$ if there are
nonempty boxes $B_1,\dots,B_k$ in $G$ with $\St(B_1)<\dots<\St(B_k)$
and $\Lay(B_s)<\Lay(B_t)$ whenever $\pi(s)<\pi(t)$ for all $s, t \in [k]$.

\begin{observation}[{\cite[Observation~2.4]{NV24}}]\label{obs:gridpi}
  If a grid of boxes of $G_n$ contains $\pi$, then $G_n$, and
  equivalently $f$, has a $\pi$-appearance; one is obtained by
  selecting one point from each of the boxes $B_1,\dots,B_k$.
\end{observation}

Two boxes are \emph{directly connected} if they share a stripe or a
multi-valued layer. A set of boxes is \emph{connected} if every two of
its boxes are joined by a chain of directly connected boxes \emph{of
  the set}, and a \emph{component} of a set of boxes is a maximal
connected subset; a set that is connected is also called a (single)
component. 

A \emph{configuration} is the order type of a set of at most $k$
boxes in a grid, and a \emph{copy} of a configuration is an actual
set of boxes of that order type. Every $\pi$-appearance in $G_n$
defines, in any grid of boxes, the configuration formed by the boxes
containing its legs; this configuration has at most $k$ components.
The legs of the appearance that fall into one component of the
configuration form an appearance of a subpattern of $\pi$ whose legs
lie in prescribed boxes, which motivates the following definition.

\begin{definition}[{$\phi$-legged $\nu$-appearance, \cite[Definition~2.6 and Section~5]{NV24}}]\label{def:legged}
Let $\nu\in\Sk{r}$, let $D$ be a component formed by boxes $B_1,\dots,B_t$, $t\le r \le k$, and let $\phi:[r]\to\{B_1,\dots,B_t\}$ be a mapping of the legs of $\nu$ into the boxes of $D$. A $\nu$-appearance $(i_1,\dots,i_r)$ in $G_n$ is \emph{$\phi$-legged} if $(i_j,f(i_j))\in\phi(j)$ for every $j\in[r]$. We say that $D$ \emph{contains} a $\phi$-legged $\nu$-appearance if one exists.
\end{definition}

The point of the decomposition into components is that appearances
found independently in the different components of a configuration
can be combined into a $\pi$-appearance.

\begin{observation}[{\cite[Observation~2.7]{NV24}}]\label{obs:combine}
Let $\pi\in\Sk{k}$ and let $\calC$ be a configuration consistent with a $\pi$-appearance, with components $\calC_1,\dots,\calC_t$, such that the restriction of the appearance to $\calC_j$ is a $\phi_j$-legged $\nu_j$-appearance, $j\in[t]$. Then for every copy $C'_1\cup\dots\cup C'_t$ of $\calC$ in which $C'_j$ is a copy of $\calC_j$, any $\phi_j$-legged $\nu_j$-appearances in $C'_j$, $j\in[t]$, together form a $\pi$-appearance.
\end{observation}

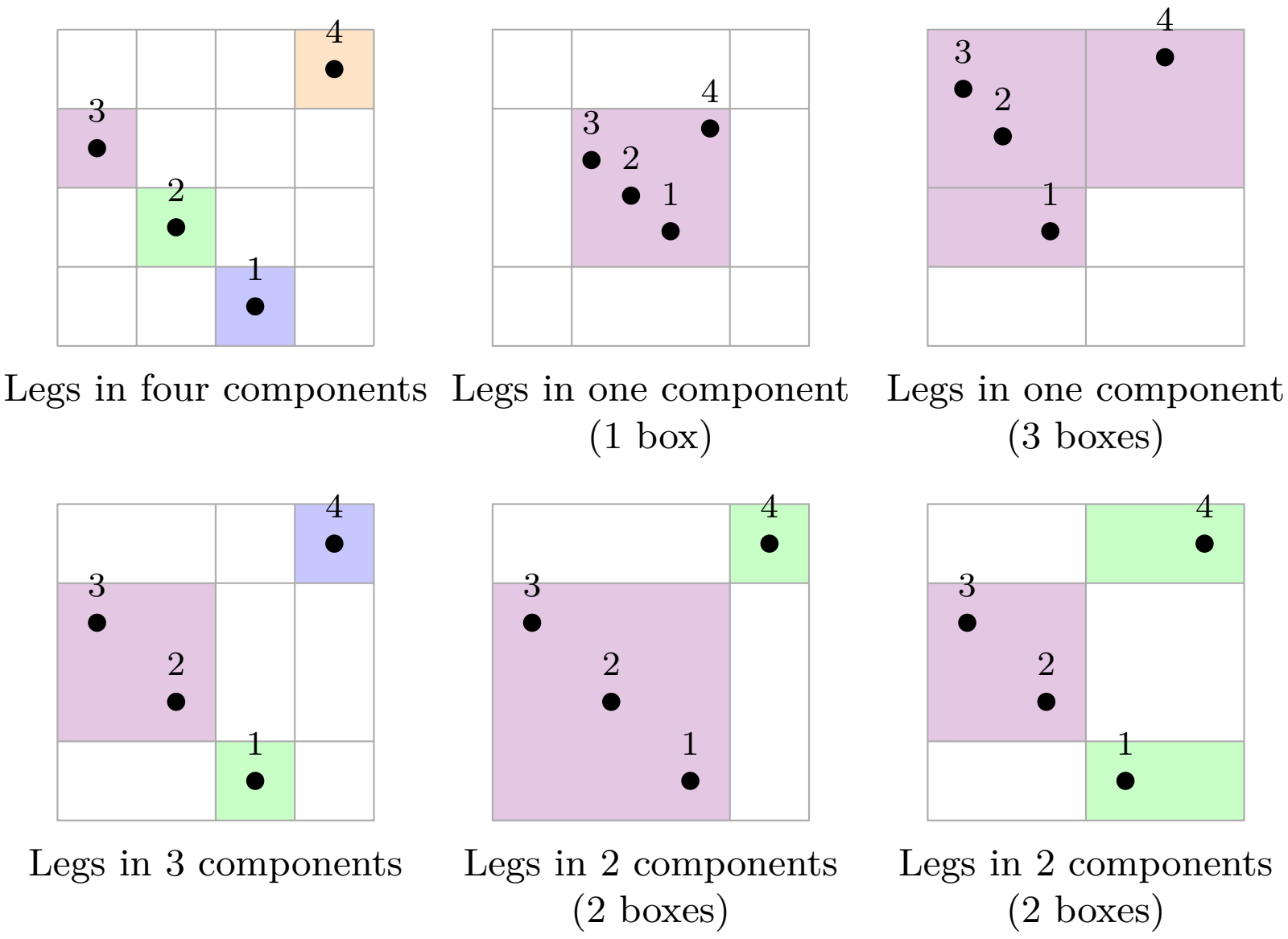
\begin{figure}[htbp]
\centering
\begin{tikzpicture}[x=0.65cm,y=0.65cm,font=\footnotesize]
\tikzset{compA/.style={fill=violet!22},compB/.style={fill=green!22},
 compC/.style={fill=blue!22},compD/.style={fill=orange!22},
 leg/.style={circle,fill=black,inner sep=1.5pt},
 gridline/.style={gray!65,thin}}
\newcommand{\cfgleg}[3]{\node[leg,label={[font=\scriptsize]above:#3}] at (#1,#2) {};}
\begin{scope}[shift={(0,0)}]
 \foreach \x/\y/\c in {0/2/compA,1/1/compB,2/0/compC,3/3/compD}
   \fill[\c] (\x,\y) rectangle ++(1,1);
 \draw[gridline,xstep=0.65cm,ystep=0.65cm] (0,0) grid (4,4);
 \cfgleg{0.5}{2.5}{3}\cfgleg{1.5}{1.5}{2}\cfgleg{2.5}{0.5}{1}\cfgleg{3.5}{3.5}{4}
 \node[below,align=center] at (2,-0.15) {Legs in four components};
\end{scope}
\begin{scope}[shift={(5.5,0)}]
 \fill[compA] (1,1) rectangle (3,3);
 \draw[gridline] (0,0) rectangle (4,4);
 \foreach \v in {1,3}{\draw[gridline] (\v,0)--(\v,4) (0,\v)--(4,\v);}
 \cfgleg{1.25}{2.35}{3}\cfgleg{1.75}{1.9}{2}\cfgleg{2.25}{1.45}{1}\cfgleg{2.75}{2.75}{4}
 \node[below,align=center] at (2,-0.15) {Legs in one component\\ (1 box)};
\end{scope}
\begin{scope}[shift={(11,0)}]
 \fill[compA] (0,1) rectangle (2,2);
 \fill[compA] (0,2) rectangle (2,4);
 \fill[compA] (2,2) rectangle (4,4);
 \draw[gridline] (0,0) rectangle (4,4);
 \draw[gridline] (2,0)--(2,4) (0,1)--(4,1) (0,2)--(4,2);
 \cfgleg{0.45}{3.25}{3}\cfgleg{0.95}{2.65}{2}\cfgleg{1.55}{1.45}{1}\cfgleg{3}{3.65}{4}
 \node[below,align=center] at (2,-0.15) {Legs in one component\\ (3 boxes)};
\end{scope}
\begin{scope}[shift={(0,-6)}]
 \fill[compA] (0,1) rectangle (2,3);
 \fill[compB] (2,0) rectangle (3,1);
 \fill[compC] (3,3) rectangle (4,4);
 \draw[gridline] (0,0) rectangle (4,4);
 \foreach \x in {2,3}{\draw[gridline] (\x,0)--(\x,4);}
 \foreach \y in {1,3}{\draw[gridline] (0,\y)--(4,\y);}
 \cfgleg{0.5}{2.5}{3}\cfgleg{1.5}{1.5}{2}\cfgleg{2.5}{0.5}{1}\cfgleg{3.5}{3.5}{4}
 \node[below,align=center] at (2,-0.15) {Legs in 3 components};
\end{scope}
\begin{scope}[shift={(5.5,-6)}]
 \fill[compA] (0,0) rectangle (3,3);
 \fill[compB] (3,3) rectangle (4,4);
 \draw[gridline] (0,0) rectangle (4,4);
 \draw[gridline] (3,0)--(3,4) (0,3)--(4,3);
 \cfgleg{0.5}{2.5}{3}\cfgleg{1.5}{1.5}{2}\cfgleg{2.5}{0.5}{1}\cfgleg{3.5}{3.5}{4}
 \node[below,align=center] at (2,-0.15) {Legs in 2 components\\(2 boxes)};
\end{scope}
\begin{scope}[shift={(11,-6)}]
 \fill[compA] (0,1) rectangle (2,3);
 \fill[compB] (2,0) rectangle (4,1);
 \fill[compB] (2,3) rectangle (4,4);
 \draw[gridline] (0,0) rectangle (4,4);
 \draw[gridline] (2,0)--(2,4) (0,1)--(4,1) (0,3)--(4,3);
 \cfgleg{0.5}{2.5}{3}\cfgleg{1.5}{1.5}{2}\cfgleg{2.5}{0.5}{1}\cfgleg{3.5}{3.5}{4}
 \node[below,align=center] at (2,-0.15) {Legs in 2 components\\ (2 boxes)};
\end{scope}
\end{tikzpicture}
\caption{Examples of configurations of a $(3,2,1,4)$-appearance. Boxes of the same color within a panel form a component. All displayed
 layers are multi-valued.}
\label{fig:configurations-3214}
\end{figure}

The proof in \cite{NV24} uses only that legs in different components
lie in distinct stripes and in distinct layers, so that their relative
index and value orders are determined by the configuration. We use the
observation in exactly that form.

\subsection{Other tools}
The tool that makes a sublinear algorithm possible is the
Marcus--Tardos theorem: a grid of boxes that does not contain $\pi$
has only linearly many nonempty boxes.
\begin{lemma}[{Marcus--Tardos \cite{MT04}}]\label{lem:MT}
For every $\pi\in\Sk{k}$ there is a constant $\kap\in\N^+$ such that for every $r\in\N$, if a grid $G_{r,r}$ contains at least $\kap\cdot r$ marked points then it contains a $\pi$-appearance among the marked points.
\end{lemma}

We use the rectangular form: a $u\times v$ $0/1$ matrix that does not
contain the permutation matrix of $\pi$ (as a submatrix pattern) has
fewer than $\kap\cdot\max\{u,v\}$ ones; this follows from
Lemma~\ref{lem:MT} by padding the matrix with zeros to a square one.

\paragraph{Erasures.} Our algorithm queries indices that may carry no
point: padded indices beyond $n$ (Section~\ref{sec:hgrid}). 
A query to such an index returns a special symbol; such
indices contribute no point to any box and are never legs of an
appearance. All counts of points below ignore them.

\paragraph{The generalized testing problem.} Our recursive procedure
solves instances of the generalized problem of
\cite[Definition~5.1]{NV24}: given $\nu\in\Sk{r}$, a component $D$ of
at most $r$ boxes and a leg mapping $\phi$, find a $\phi$-legged
$\nu$-appearance in $D$ or an unrestricted $\pi$-appearance. 

\section{The approach in a nutshell}\label{sec:nutshell}

The algorithm has two conceptually separate parts: a \emph{hierarchical
grid} of boxes, which is a static (random) object determined by $f$
and by independent samples, and a \emph{recursive search that navigates this grid} looking for
appearances of a subpattern of $\pi$ with prescribed leg positions. 

\paragraph{The hierarchical grid.} The hierarchical grid is a nested sequence of $h$ grids of
boxes of the whole point grid, level $0$ being the single box
$\bx([n],R(f))$. From one level to the next, every stripe is split
into $m=\mathrm{polylog}(n)$ child stripes of equal size and every
layer is split into child layers of roughly equal mass, so that
$h=\Theta(\log n/\log\log n)$ levels bring the stripes down to
polylogarithmic size. The splitting is driven by samples: a box is
\emph{dense} if it holds at least a $\beta=1/\mathrm{polylog}(n)$
fraction of the sampled points of its stripe, and only dense boxes are
refined further. Consequently every stripe and every multi-valued
layer contains at most $d=O(1/\beta)$ dense boxes, and the level-$j$
grid, although it has $m^{j}$ stripes, has only $O(dm^j)$ dense
boxes, each of which is a ``local'' object that the algorithm can
locate with polylogarithmically many queries. A point of $G_n$
\emph{survives} if it lies in a dense box at every level. The points
that do not survive are lost to the analysis, and the Marcus--Tardos
theorem, applied locally around every refined box, shows that the
total loss over all levels is a small fraction of $n$, unless the
sampled points themselves already exhibit a $\pi$-appearance.

\paragraph{Types of appearances.} Fix a matching $M$ of
$\pi$-appearances all of whose legs survive. At every level $j$, the
legs of an appearance $\calO\in M$ lie in dense level-$j$ boxes, which
form a configuration with some components; each component, together
with the set $S\subseteq[k]$ of legs of $\calO$ in it and the mapping
$\phi$ of these legs into the boxes, is an \emph{instance} $(j,S,\phi)$
of the generalized testing problem for the pattern $\pi|_S$. As the
level increases, boxes shrink and components can only split, so the
instances induced by a fixed appearance form a tree: along a
root-to-leaf path the leg set $S$ stays the same for a while (the
component may spread over more boxes, but this can happen at most
$k-1$ times, since the number of boxes grows) and then splits into
smaller leg sets (at most $k-1$ times, since the pattern gets
shorter). The remaining, and typically long, stretches of the path
are those in which the instance keeps the same legs and the same
number of boxes while the domain shrinks by a factor of $m$ per
level. In \cite{NV24} this is the \emph{self-recursion}, and it is
where distance is lost.

\paragraph{The search.} Given an instance $(j,S,\phi)$, the search
samples polylogarithmically many \emph{anchor} indices from the stripe
of the box $\phi(a)$ of a fixed leg $a\in S$, and follows each anchor
point down the grid: at every level $t\ge j$ it locates the dense
level-$t$ box containing the anchor and enumerates, using only local
queries, the polylogarithmically many single-component instances at
level $t$ that refine $\phi$ and have the anchor's box as the box of
leg $a$. For each of these it either queries the (polylogarithmically
small) stripes of its boxes at the bottom level, or, if at the next
level the legs split into several components, calls itself on the
component instances and combines the answers by
Observation~\ref{obs:combine}. Recursive calls are made only at
splits, so the recursion has depth at most $k-1$; the descent along
the levels is a loop inside one call.

\paragraph{Why no distance is lost.} The analysis never measures the
density of the matching inside the region of an instance. Instead, an
instance $(j,S,\phi)$ is \emph{supported} if the number of appearances
of $M$ inducing it is at least a $\lambda=1/\mathrm{polylog}(n)$
fraction of the size $\mu_j$ of a level-$j$ stripe. Since the
appearances of $M$ are disjoint, this says precisely that a $\lambda$
fraction of the indices of the stripe of $\phi(a)$ are $a$-legs of
inducing appearances, so a random anchor hits one of them with
probability $\lambda$, and a hit anchor leads the descent, without
further sampling, to the instances induced by that very appearance at
every deeper level. A single global pruning of $M$, performed once in
the analysis, makes every instance induced by any remaining
appearance at any level supported with the same $\lambda$; the price
of the pruning is paid once, against the original matching, rather
than once per level.

\section{Our techniques and the modifications with respect to
  \cite{NV24}}\label{sec:techniques}

This section is addressed to readers familiar with
\cite[Section~5]{NV24}. We first recall, informally, the structure of
the algorithm there and the two places where it loses distance, and
then describe the modifications, each of which removes one of the
losses. The formal counterparts are in
Sections~\ref{sec:hgrid}--\ref{sec:search}.

\paragraph{The algorithm of \cite{NV24} and its losses.} The
procedure $\AlgTest_\pi(\nu,\phi,D,m,\eps)$ of \cite{NV24} receives an
instance of the generalized problem together with a distance parameter
$\eps$, promising a matching of $\phi$-legged $\nu$-appearances in
$D$ of size $\eps|D|$. It grids $D$ into an $m\times m$ grid of
subboxes, deletes (``sparsifies'') the stripes and layers that contain
more than $d$ marked subboxes, and classifies the appearances of the
matching according to the number of components of the configuration
formed by their legs in the refined grid. If most appearances lie in
single-component configurations, it samples one copy $D'$ of such a
configuration and calls itself on $D'$ with the \emph{same} pattern
$\nu$ (the \emph{self-recursion}); otherwise the legs split into
shorter subpatterns in different components, and it calls itself on
all copies of these configurations with the \emph{shorter} patterns
(the \emph{side-recursion}). The side-recursion occurs at most $k-1$
times along a branch, so a constant-factor loss of distance can be
afforded at each of its steps. The self-recursion is the problem. Its
depth is the number $a=\log_m n$ of grid levels, and each
self-recursive call loses a constant factor (depending on $k$ and $d$)
in the distance parameter; the loss compounds to $\eps^{\Theta(k^a)}$,
which forces $m=n^{1/a}$ with $a\le\log\log\log n$. To obtain
$\mathrm{polylog}\,n$ queries one needs $m=\mathrm{polylog}\,n$, hence
$\Theta(\log n/\log\log n)$ levels, and then no loss per level, not
even a constant factor, can be afforded.

The loss has two sources, and both are consequences of measuring
distance relative to the \emph{current region} $D$.
\begin{enumerate}[label=(\roman*)]
\item \emph{Re-gridding.} The sparsification at a level deletes a
  $\Theta(\kap/d)$ fraction of the points of $D$. This is a fixed
  fraction of the region, whereas the matching inside $D$ has, after
  the previous self-recursion step, density only $1/\mathrm{poly}(d)$
  (see (ii)). So $d$ would have to grow with the depth, and the
  loss feeds back into itself.
\item \emph{Sampling a copy.} The appearances in single-component
  configurations are shared among the copies of these configurations.
  A subbox lies in $\mathrm{poly}(d)$ copies, so the copies overlap and
  their total size exceeds $|D|$ by a $\mathrm{poly}(d)$ factor; the
  density of the matching inside an average copy is therefore a
  $\mathrm{poly}(d)$ factor below its density in $D$. Recursing on one
  sampled copy, with the distance normalized by the size of the copy,
  pays this factor at every level.
\end{enumerate}

\paragraph{Grid once; charge all losses to the original matching.}
Our grid is a single object, the \emph{hierarchical grid} of
Section~\ref{sec:hgrid}: a nested sequence of $h=\Theta(\log n/\log\log
n)$ grids of boxes of the whole domain, in which the level-$(j+1)$
stripes are the $m$ children of the level-$j$ stripes and the
level-$(j+1)$ layers refine the level-$j$ layers. The
hierarchical grid has $m^j$ stripes and at most $4m^j$ layers at
level $j$, so it is far too large to be computed; it is a random
object determined by $f$ and by one independent sample per stripe and
per multi-valued layer, and the algorithm evaluates only the parts it
needs, from the same samples it would have used for the full grid
(Section~\ref{sec:local}). On the parts that the algorithm looks at,
the algorithmic grid and the theoretical grid \emph{coincide}, and all
probabilistic statements are made about the theoretical grid.

The construction of the grid is independent of the recursive search:
nothing in it is conditioned on the ``success'' of a step of the
search. This is what allows the losses of the grid to be charged
globally. We do not delete heavy stripes and layers. Instead, a box
holding fewer than a $\beta=1/\mathrm{polylog}(n)$ fraction of the
points of its stripe is simply not refined, which bounds the number of
dense boxes per stripe and per multi-valued layer by $d=O(1/\beta)$
automatically, and the only points lost are those in non-dense
boxes. The Marcus--Tardos theorem is applied \emph{locally}, three
times per refinement (to the children of a stripe, of a layer, and of
a box), to show that the points lost at one level number at most
$\delta n$ with $\delta=\Theta(\eps/(kh))$, unless one of the local
occupancy matrices contains $\pi$, in which case the sampled points
witness a $\pi$-appearance (Section~\ref{sec:flags}). Since the loss
is measured against the whole domain at every level, the losses of the
$h$ levels simply add up to a small fraction of the original matching.
This removes source (i).

\paragraph{Instances, with support measured against a stripe.}
The recursive search handles all configuration types ``in parallel'',
as in \cite{NV24}: for every type there is a thread, and if the
matching is large, one of the threads finds a $\pi$-appearance. The
type of an appearance is defined by the hierarchical grid rather than
by a grid that is recomputed at each level. Precisely, a
$\pi$-appearance $\calO$ all of whose legs survive induces, at every
level $j$, the instances $(j,S,\phi)$ given by the components of the
configuration of its legs in the level-$j$ grid
(Definition~\ref{def:state}); an instance here is exactly an instance
$(\nu,\phi,D)$ of the generalized problem of \cite{NV24} with
$\nu=\pi|_S$ and $D=\phi(S)$. Since components only split as the level
increases (Observation~\ref{obs:split}), the instances induced by
$\calO$ at the various levels refine one another, and a thread of the
search follows a chain of them.

The main definitional change is how the amount of matching carried by
an instance is measured. In \cite{NV24} it is the density of the
matching inside the region $D$; here the \emph{support} of an instance
$(j,S,\phi)$ is the number of appearances of the matching inducing it,
divided by $\mu_j$, the size of a level-$j$ stripe. Because the
appearances of the matching are index-disjoint and their $a$-legs,
for a fixed leg $a\in S$, all lie in the box $\phi(a)$, support
$\lambda$ means that a $\lambda$ fraction of the indices of the stripe
$\St(\phi(a))$ are $a$-legs of inducing appearances. This is exactly
the quantity that a uniform sample from that stripe detects, and it
does not depend on how many boxes the instance has or how they
overlap with other instances.

\paragraph{The one-time normalization.} With support measured this
way, the $\mathrm{poly}(d)$ factor of source (ii) is paid once,
globally, instead of once per level. The number of instances at level
$j$ is at most $\Lambda m^j$ with $\Lambda=(4k^2d)^k$: an instance is
determined by one of its boxes, by the at most $k-1$ further boxes of
its component, each directly connected to an earlier one (at most $2d$
choices each), and by the assignment of legs to boxes
(Claim~\ref{claim:count}). The factor $\Lambda$ is the same count of
copies and leg mappings through a box that appears in the proof of
\cite[Claim~5.7]{NV24}. Now prune the matching: as long as some
instance is induced by fewer than $\lambda\mu_j$ remaining
appearances, remove all of them. Each instance is charged at most
once, so the total number of removed appearances is at most
$\sum_j\Lambda m^j\cdot\lambda\mu_j=\Lambda\lambda(h+1)n$, which is a
small fraction of the matching once
$\lambda=\Theta(\eps/(k\Lambda h))=1/\mathrm{polylog}(n)$. After the
pruning, \emph{every} instance induced by \emph{any} remaining
appearance at \emph{any} level is $\lambda$-supported
(Claim~\ref{claim:prune}). This is a lower bound valid for every
instance, not an average over sampled copies, and $\lambda$ is the
same at all levels, so nothing deteriorates with the depth. The claim
replaces the averaging arguments of \cite[Claims~5.7, 5.9
and~5.10]{NV24}.

\paragraph{Following an anchor instead of recursing on a region.}
With the support guarantee, the self-recursion disappears
altogether. The new $\AlgTest_\pi(\nu,\phi,D,j)$
(Algorithm~\ref{alg:search}) samples $T=O(\lambda^{-1}\log^2n)$
\emph{anchor} indices uniformly from the stripe $\St(\phi(a))$ of a
fixed leg $a$ of $\nu$, once. If the instance is supported, a sampled
anchor is the $a$-leg of a supporting appearance $\calO$ with
probability at least $\lambda$, so some anchor is such a leg \whp.
Having fixed an anchor $i$, the algorithm follows the point
$(i,f(i))$ down the nested grid: at every level $t\ge j$ it locates
the dense level-$t$ box containing the point and enumerates all
single-component leg mappings of the legs of $\nu$ into dense
level-$t$ boxes that refine $\phi$ and map $a$ to the anchor's
box. There are at most $(2kd)^{k-1}k^k$ of them, they are found with
local queries only, and the leg mapping of $\calO$ itself at level $t$
is among them. This descent involves no sampling, no distance
parameter and no normalization; it is a loop inside one call, and it
replaces the self-recursion of \cite{NV24}.

A recursive call is made only when the legs of $\nu$ \emph{split}
into $p\ge2$ components at the next level, and then with shorter
patterns, so the depth of the recursion is at most $k-1$. Moreover, the
component instances at a split are induced by the \emph{same}
appearance $\calO$ and are therefore supported by
Claim~\ref{claim:prune}. This is what makes the multi-component case
simple: in \cite{NV24} (and in Case~4 of the $\sqrt n$ sketch in
Section~\ref{sec:sqrtn}) one has to test the shorter patterns in
\emph{all} copies of a multi-component configuration, since one is
only assured of the existence of a copy all of whose components are
far; here the recursive calls are made only for the configurations
enumerated around the anchor, each of which is supported whenever the
anchor is a leg of a supporting appearance. At the bottom level the
stripes have fewer than $m$ indices, and an instance is solved by
querying its boxes' stripes in full.

\paragraph{Accounting.} A call of $\AlgTest_\pi$, excluding its
recursive calls, makes $T\cdot h\cdot(2kd)^{k-1}k^k\cdot
\mathrm{polylog}(n)=(\log n/\eps)^{O(k)}$ queries, and it spawns at
most $(\log n/\eps)^{O(k)}$ recursive calls, all on instances with
fewer legs. The recursion tree has depth at most $k-1$, which gives
the bound $(\log n/\eps)^{O(k^2)}$ of Theorem~\ref{thm:main}
(Section~\ref{sec:query}). We have made no attempt to optimize the
exponent.


\section{Hierarchical gridding}\label{sec:hgrid}

The main tool in \cite{NV24} is the gridding procedure,
which refines the initial box $[n]\times R$ (a one-box grid) into
$G_{m,m}$ grids, thus approximating $G_n$ by much smaller
grids, and detects the situation where $\pi$ is already contained
among the boxes (in the sense of Section~\ref{sec:prelim}).

In \cite{NV24} the gridding is done recursively, interleaved with the
whole algorithm on the sampled region, losing some
distance at every level. This is not needed, as nowhere do we condition
on the ``success'' of a partial step in order to proceed to the next.
Here gridding is applied once, producing a nested sequence of grids, which we call the \emph{hierarchical grid}. The hierarchical
grid is a random object determined by $f$ and by independent samples;
it is far too large to be computed, and the algorithm evaluates only
the parts it needs (Section~\ref{sec:local}). We first define the grid
and prove its properties {\em as if it were computed in full}.

\subsection{Parameters}\label{sec:params}
Fix $\pi\in\Sk{k}$, $k\ge2$, and $\eps\in(0,1)$. Let $\kappa=\kap$ be the constant of Lemma~\ref{lem:MT}. Let
\[
m=2^{\lceil 2\log_2(k\kappa\log n/\eps)\rceil},\qquad N=2^{\lceil\log_2 n\rceil},\qquad h=\lfloor\log_m N\rfloor,
\]
so that $m$ and $N$ are powers of two, $n\le N<2n$, and $(k\kappa\log
n/\eps)^2\le m<2(k\kappa\log n/\eps)^2$; thus $m$ is polylogarithmic in $n$ for constant $k$ and $\eps$, and $h = \Theta (\log n/\log
\log n)$.  We pad $f$ to the index set $[N]$ by declaring the indices in $(n,N]$ erased (Section~\ref{sec:prelim}); the padded function has at most $N$ points, and a matching of $\pi$-appearances of size $\eps n/k$ in $f$ is a matching of size at least $\alpha N$ in the padded function, where
\[
\alpha=\frac{\eps}{2k}.
\]

$m$ is the number of child stripes into which every stripe (initially
the single stripe $[N]$) is partitioned at each level, and $h$ is the
number of levels.

For $j\in\{0,1,\dots,h\}$ let $\mu_j=N/m^j$; $\mu_j$ is the size of
the stripes at level $j$,  and $\mu_h<m$. Set
\[
K=10\kappa^2 = \Theta(1),\qquad \delta=\frac{\alpha}{4h} = \Theta (
\frac{\log \log n}{\log n}),\qquad \beta=\frac{\delta}{2K} <
\delta,\qquad d=\Big\lceil\frac{4}{\beta}\Big\rceil = \Theta (\log
n/\log \log n) ,
\]
We assume $n$ is large enough that $d\le m$.
Finally, the sample sizes are
\[
s_X=\Big\lceil \frac{8(2d+2)}{\beta^2}\log^2 N\Big\rceil ,\qquad s_R=\lceil 32\,(dm)^2\log^2 N\rceil .
\]
All of $m,h,d,\beta^{-1},s_X,s_R$ are polynomial in $k\kappa\log n/\eps$.

\subsection{Stripes, layers and boxes of level \texorpdfstring{$j$}{j}}
\emph{Stripes.} For $j\in\{0,\dots,h\}$, the level-$j$ stripes are the $m^j$ contiguous intervals of $[N]$ of size $\mu_j$. Each level-$j$ stripe $X$ is contained in a unique level-$(j-1)$ stripe, its \emph{parent} $P$, and $P$ has exactly $m$ \emph{children}. The level-$0$ stripe is $[N]$.

\emph{Layers.} The level-$j$ layers form a partition $\calL_j$ of $\R$
into intervals, with $\calL_0=\{\R\}$ and $\calL_j$ refining
$\calL_{j-1}$: every level-$j$ layer $Y$ is contained in a unique
level-$(j-1)$ layer, its \emph{parent} $R$, and the children of $R$
partition $R$. A layer is \emph{single-valued} if it is a singleton
interval $\{v\}$, and \emph{multi-valued} otherwise. (This differs
slightly from \cite[Definition~4.2]{NV24}: a multi-valued
layer in our sense is an interval of positive length, which may happen
to contain only one value of $R(f)$; such a layer is treated like any
other multi-valued layer, which is necessary because the algorithm
cannot tell the two cases apart from samples.)
A single-valued layer has exactly one child, itself. The children of a multi-valued layer are defined in Section~\ref{sec:hlayering} by sampling.

\emph{Boxes.} A level-$j$ box is $\bx(X,Y)$ for a level-$j$ stripe $X$ and a level-$j$ layer $Y$; its parent is the level-$(j-1)$ box $\bx(P,R)$. We write $\St(\bx(X,Y))=X$ and $\Lay(\bx(X,Y))=Y$. The level-$j$ boxes form a grid of boxes of $G_N$ with $m^j$ stripes and $|\calL_j|$ layers, to which the notions of Section~\ref{sec:prelim} (order, components, configurations, $\phi$-legged appearances) apply.

\emph{Samples.} For every level $j\ge1$ and every level-$j$ stripe $X$, let $\calQ_X$ be a multiset of $s_X$ indices drawn independently and uniformly from $X$. For every level $j\ge1$ and every multi-valued level-$(j-1)$ layer $R$, let $\calQ_R$ be a multiset of $s_R$ indices drawn independently and uniformly from the index set $U_R$ defined below (if $U_R\neq\emptyset$). All samples are independent, and the sample of a stripe or layer at level $j$ is drawn after the dense boxes of level $j-1$ have been determined. Every sampled index is queried.

\emph{Dense and marked boxes.} The level-$0$ box $\bx([N],\R)$ is dense. For $j\ge1$, a level-$j$ box $\bx(X,Y)$ is a \emph{candidate} if its parent $\bx(P,R)$ is dense. A candidate box is \emph{marked} if some $q\in\calQ_X$ satisfies $f(q)\in Y$, and it is \emph{dense} if
\[
|\{q\in\calQ_X: f(q)\in Y\}|\ \ge\ \beta\, s_X .
\]
Boxes that are not candidates are neither marked nor dense; in particular, once a point lies in a non-dense box at some level, it lies in non-dense boxes at all deeper levels. We say that a point \emph{survives} if it lies in a dense box at every level $0,\dots,h$.

For a level-$(j-1)$ layer $R$ we let $U_R$ be the union of the level-$(j-1)$ stripes $P$ such that $\bx(P,R)$ is dense, and we define the \emph{mass} of a value interval $J\subseteq R$ as
\[
\mathrm{M}(J)=|\{i\in U_R: f(i)\in J\}| ,
\]
the number of points in dense level-$(j-1)$ boxes of layer $R$ whose value lies in $J$. Note that every point of $U_R$ with value in $R$ lies in a dense box $\bx(P,R)$, since every stripe $P$ has exactly one box in layer $R$.

\subsection{Hierarchical layering}\label{sec:hlayering}
The children of a multi-valued level-$(j-1)$ layer $R$ are computed by the following variant of $\Layering$ \cite[Algorithm~1]{NV24}. The difference from \cite{NV24} is that the mass is estimated for the box $\bx(U_R,R)$, whose index set $U_R$ is a union of at most $d$ stripes of size $m\mu_j$, while the target mass of a child is $\mu_j$, the size of a level-$j$ stripe. For a value interval $J\subseteq R$, its \emph{empirical mass} is
\[
\widehat{\mathrm{M}}(J)=|U_R|\cdot\frac{|\{q\in\calQ_R: f(q)\in J\}|}{s_R}.
\]

\begin{algorithmbox}{$\HGridding$: children of a multi-valued level-$(j-1)$ layer $R$}\label{alg:hlayering}
\item If $U_R=\emptyset$, $R$ has a single child, $R$ itself. Otherwise sort the values $f(q)$, $q\in\calQ_R$, with $f(q)\in R$.
\item Every sampled value $v$ with $\widehat{\mathrm{M}}(\{v\})>\mu_j$ becomes a single-valued child $\{v\}$.
\item In each maximal subinterval of $R$ between consecutive single-valued children of Step~2 (including the two end intervals), scan the remaining sampled values in increasing order and greedily group consecutive sampled values into groups of empirical mass at most $2\mu_j$: close the current group before a value whose addition would make the empirical mass exceed $2\mu_j$. Extend the groups to a partition of the subinterval into contiguous value intervals, cutting immediately above the largest sampled value of each closed group (the first group starts at the left end of the subinterval and the last one ends at its right end); a subinterval with no sampled value is one child. Each such interval is a multi-valued child.
\end{algorithmbox}

The cut rule is canonical, so the children of $R$ are a function of $\calQ_R$ and of the values at the sampled indices; every child is a value interval whose mass is the sum of the masses of the sampled values it contains plus the masses of the unsampled values between them, and the empirical mass is additive over disjoint intervals.

Claims~\ref{claim:layers} and~\ref{claim:stripes} below are proved together by induction on the level: the proof of Claim~\ref{claim:layers} for level $j$ uses Claim~\ref{claim:stripes}(c) for level $j-1$, and the proof of Claim~\ref{claim:stripes} for level $j$ uses Claim~\ref{claim:layers}(b),(c) for level $j$. Each claim asserts that, conditioned on the grid up to the point where its samples are drawn and on the earlier claims, its conclusion fails with probability at most $N^{-2\log N}$; summing over the at most $2h+2\le 2\log_2N+4$ conditional failure probabilities, all conclusions hold simultaneously at all levels with probability at least $1-N^{-\log N}$ (for $N$ large), which is the event $\calE$ defined after Claim~\ref{claim:stripes}.

\begin{claim}[Layers]\label{claim:layers}
Let $j\in[h]$. Condition on the grid up to level $j-1$, assume that every multi-valued level-$(j-1)$ layer has at most $d$ dense boxes and that $|\calL_{j-1}|\le4m^{j-1}$. Then with probability at least $1-N^{-2\log N}$ over the samples $\calQ_R$ of level $j$, the following hold.
\begin{enumerate}[label=(\alph*)]
\item For every multi-valued level-$(j-1)$ layer $R$ with $U_R\ne\emptyset$ and every value interval $J\subseteq R$, $|\widehat{\mathrm{M}}(J)-\mathrm{M}(J)|\le\mu_j/4$.
\item Every multi-valued level-$j$ layer $Y$ with parent $R$ has $\mathrm{M}(Y)\le 3\mu_j$, and every single-valued child produced in Step~2 has $\mathrm{M}(\{v\})\ge 3\mu_j/4$.
\item A multi-valued level-$(j-1)$ layer $R$ has at most $2\mathrm{M}(R)/\mu_j+3/2$ children, and the number $|\calL_j|$ of level-$j$ layers is at most $4m^j$.
\end{enumerate}
\end{claim}

\begin{proof}
By the assumption on level $j-1$ (for $j=1$ there is one box), $|U_R|\le d\mu_{j-1}=dm\mu_j$. For a fixed interval $J$, $\widehat{\mathrm{M}}(J)$ is $|U_R|$ times the average of $s_R$ independent indicators with mean $\mathrm{M}(J)/|U_R|$, so by Hoeffding's inequality \cite{Hoe63}
\[
\Pr\big[|\widehat{\mathrm{M}}(J)-\mathrm{M}(J)|>\mu_j/4\big]\le 2\exp\Big(-2s_R\Big(\frac{\mu_j}{4|U_R|}\Big)^2\Big)\le 2\exp\Big(-\frac{s_R}{8(dm)^2}\Big)\le 2e^{-4\log^2 N}.
\]
As $J$ varies over the value intervals contained in $R$, the pair (set of points of $U_R$ with value in $J$, set of sampled indices with value in $J$) takes at most $N^2+1$ values, since it is determined by the first and the last point of $J$; and there are at most $4m^{j-1}\le N$ layers $R$. Hence (a) holds for level $j$ with probability at least $1-2N(N^2+1)e^{-4\log^2N}\ge1-N^{-2\log N}$.

For (b), a single-valued child has empirical mass greater than $\mu_j$ and hence mass at least $3\mu_j/4$. A multi-valued child formed in Step~3 has empirical mass at most $2\mu_j$ and hence mass at most $9\mu_j/4<3\mu_j$. A subinterval with no sampled value has empirical mass $0$ and mass at most $\mu_j/4$.

For (c), let $\ell_1$ be the number of single-valued children of $R$ and $\ell_2$ the number of groups in Step~3 that were closed by the rule. A closed group has empirical mass greater than $\mu_j$, because the next value, which has empirical mass at most $\mu_j$, would have made the mass exceed $2\mu_j$. The single-valued children and the closed groups are disjoint subintervals of $R$, so by additivity $(\ell_1+\ell_2)\mu_j<\widehat{\mathrm{M}}(R)\le\mathrm{M}(R)+\mu_j/4$. Besides the closed groups there is at most one unclosed group in each of the $\ell_1+1$ subintervals of Step~3, so the number of children is at most $\ell_2+(\ell_1+1)+\ell_1\le 2(\ell_1+\ell_2)+1\le 2\mathrm{M}(R)/\mu_j+3/2$. Summing over the multi-valued level-$(j-1)$ layers, whose masses sum to at most $N$ since each point lies in one layer, and adding the single-valued level-$(j-1)$ layers,
\[
|\calL_j|\le \frac{2N}{\mu_j}+\frac{3}{2}|\calL_{j-1}|=2m^j+\frac32|\calL_{j-1}|\le 2m^j+6m^{j-1}\le 4m^j
\]
for $m\ge3$, using the assumption $|\calL_{j-1}|\le 4m^{j-1}$.
\end{proof}

\subsection{Dense boxes of level \texorpdfstring{$j$}{j}}
For a level-$j$ stripe $X$ with parent $P$, the \emph{candidate sets} of $X$ are the following subsets of $X$: for every dense level-$(j-1)$ box $\bx(P,R)$ and every child $Y$ of $R$, the set $\{i\in X: f(i)\in Y\}$ (the candidate box $\bx(X,Y)$); for every dense $\bx(P,R)$, the set $\{i\in X: f(i)\in R\}$; and the set of $i\in X$ that lie in no dense $\bx(P,R)$ (this includes the erased indices of $X$). There are at most $|\calL_j|+d+1\le 5m^j$ candidate sets.

\begin{claim}[Stripes]\label{claim:stripes}
Let $j\in[h]$. Condition on the grid up to the layers of level $j$ and assume that Claim~\ref{claim:layers}(b),(c) hold at level $j$. Then with probability at least $1-N^{-2\log N}$ over the samples $\calQ_X$ of level $j$, the following hold for every level-$j$ stripe $X$.
\begin{enumerate}[label=(\alph*)]
\item For every union $W$ of at most $2d+1$ candidate sets of $X$, $\big|\,|W|/\mu_j-|\{q\in\calQ_X: q\in W\}|/s_X\,\big|\le\beta/4$.
\item Every dense level-$j$ box $\bx(X,Y)$ has $\den(X,Y)\ge 3\beta/4$, and every candidate box with $\den(X,Y)\ge 5\beta/4$ is dense.
\item $X$ contains at most $4/(3\beta)\le d$ dense boxes, and every multi-valued level-$j$ layer contains at most $4/\beta\le d$ dense boxes.
\end{enumerate}
\end{claim}

\begin{proof}
For a fixed $W$, Hoeffding's inequality gives failure probability at most $2\exp(-2s_X(\beta/4)^2)\le 2e^{-(2d+2)\log^2N}$. There are at most $(5m^j)^{2d+1}\le(5N)^{2d+1}$ unions $W$ and at most $N$ stripes, so (a) fails for level $j$ with probability at most
\[
2N(5N)^{2d+1}e^{-(2d+2)\log^2N}\le N^{-2\log N}
\]
for $N$ large. Item (b) is (a) applied to a single candidate box. For (c), the dense boxes of $X$ are disjoint subsets of $X$ of size at least $3\beta\mu_j/4$ each, and there are $\mu_j$ indices in $X$. The dense boxes of a multi-valued layer $Y$ lie in distinct stripes, each has at least $3\beta\mu_j/4$ points, all of these points lie in dense parent boxes and hence count towards $\mathrm{M}(Y)\le 3\mu_j$ (Claim~\ref{claim:layers}(b)), so there are at most $4/\beta$ of them. Finally $d\ge 4/\beta$.
\end{proof}

\begin{definition}\label{def:good-event-E}
Let $\calE$ denote the event that the conclusions of Claims~\ref{claim:layers} and~\ref{claim:stripes} hold at all levels $j\in[h]$. 
\end{definition}
By the induction described before Claim~\ref{claim:layers}, $\Pr[\calE]\ge1-N^{-\log N}$. All statements below are conditional on $\calE$.

\noindent
{\bf Summary: } On $\calE$, at every level $j$ the level-$j$ grid has
at most $4m^j$ layers, every stripe and every multi-valued layer
contains at most $d$ dense boxes (hence there are at most $dm^j$ dense
boxes), and every dense box has density at least $3\beta/4$. The
reader should assume from now on that this is the case. Note that,
unlike in \cite{NV24}, the Marcus--Tardos lemma is not used to bound
the number of dense boxes (density does that); it is used in
Section~\ref{sec:flags} to bound the number of points lost to
non-dense boxes at each refinement, and where its hypothesis fails a
$\pi$-appearance is found among the sampled points.

\begin{observation}[Components only split]\label{obs:split}
If two level-$j$ boxes are directly connected, then their parents are equal or directly connected. Consequently, for a $\pi$-appearance $\calO$ all of whose legs survive, the partition of $[k]$ into the components of the configuration formed by the level-$j$ boxes containing the legs of $\calO$ refines the corresponding partition at level $j-1$.
\end{observation}

\begin{proof}
Two level-$j$ boxes in the same stripe have parents in the same stripe. Two level-$j$ boxes in the same multi-valued layer $Y$ have parents in the parent $R$ of $Y$, and $R$ is multi-valued since the only child of a single-valued layer is itself.
\end{proof}

A single-valued layer may contain many dense boxes, but it creates no direct connections, so the graph on dense level-$j$ boxes in which directly connected boxes are adjacent has maximum degree at most $2d$ by Claim~\ref{claim:stripes}(c).

\subsection{Local access and the coupling with the algorithm}\label{sec:local}
The algorithm never computes the hierarchical grid in full. It uses, for every stripe and every multi-valued layer, a private random stream from which $\calQ_X$ or $\calQ_R$ is read when first needed; the sampling domain $U_R$ of a layer is determined by the dense boxes of level $j-1$, which the algorithm computes, when it needs them, exactly as in the definition. Since each stream is read in the same way regardless of the order in which the algorithm visits stripes and layers, the objects computed by the algorithm coincide with those of the hierarchical grid, and the event $\calE$ is an event about the streams alone. In particular, adaptivity of the algorithm does not affect the analysis of the grid.

Two local procedures are used throughout. For a multi-valued level-$j$ layer $Y$, $\Cols_j(Y)$ returns the list of level-$j$ stripes $X$ such that $\bx(X,Y)$ is dense; for a level-$j$ stripe $X$, $\Rows_j(X)$ returns the list of level-$j$ layers $Y$ (described by their endpoints) such that $\bx(X,Y)$ is dense. The lists have length at most $d$, and $\Cols_j$ is used only for multi-valued layers, whose ancestors are multi-valued as well.

$\Cols_j(Y)$ is computed as follows. Let $R$ be the parent of $Y$. Compute $\Cols_{j-1}(R)$ recursively; this is the list of the at most $d$ stripes forming $U_R$. Read $\calQ_R$ and run Algorithm~\ref{alg:hlayering} to obtain the children of $R$, among them $Y$. For every stripe $P$ in the list and every child stripe $X$ of $P$, read $\calQ_X$ and count the sampled indices with value in $Y$; these all lie in the dense box $\bx(P,R)$, so $\bx(X,Y)$ is dense if and only if the count is at least $\beta s_X$. Writing $U_j$ for the number of queries made by $\Cols_j$,
\[
U_0=0,\qquad U_j\le U_{j-1}+s_R+d\,m\,s_X .
\]
$\Rows_j(X)$ is computed as follows. Let $P$ be the parent of $X$. Compute $\Rows_{j-1}(P)$ recursively. For every multi-valued $R$ in the list, compute $\Cols_{j-1}(R)$, read $\calQ_R$ and run Algorithm~\ref{alg:hlayering} to obtain the children of $R$; a single-valued $R$ has itself as its child. Read $\calQ_X$ and, for each sampled index $q$ with $f(q)$ in some $R$ of the list, attribute it to the child of $R$ containing $f(q)$; return the children with at least $\beta s_X$ attributed samples. Writing $V_j$ for the number of queries,
\[
V_0=0,\qquad V_j\le V_{j-1}+d\,(U_{j-1}+s_R)+s_X .
\]
Hence $U_j\le j(s_R+dms_X)$ and $V_j\le j\big(d(U_{j-1}+s_R)+s_X\big)$ are polynomial in $k\kappa\log n/\eps$. Given an index $i$ and its level-$j$ stripe $X$, the list $\Rows_j(X)$ determines whether $(i,f(i))$ lies in a dense level-$j$ box and, if so, which one.

\subsection{A simple $\tilde{O}(\sqrt{n})$ algorithm}\label{sec:sqrtn}

The goal of this section is to illustrate, in the simplest setting,
the role of the gridding and the two kinds of recursion that the
general algorithm uses: the reduction to \emph{shorter} patterns with
prescribed leg positions (the side-recursion), and the reduction to
the \emph{same} pattern on a smaller domain (the self-recursion). For
this section only, we use a single level of refinement, taken from
\cite{NV24}: we grid $G_n$ once into an $m_1\times m_1$ grid of boxes
with $m_1=\sqrt n$, and solve each box by brute force. The reader may
think of $\eps$ and $k$ as constants and ignore $\mathrm{polylog}(n)$
factors; constants are not optimized. We fix the forbidden pattern
$\pi=(3,2,1,4)$; the same reasoning applies to every
$\pi\in\Sk{4}$, and, with more cases, to every $k$.

\paragraph{The one-level grid.} Starting from the single box
$[n]\times\R$, we first partition the range into $m_1$ layers of
roughly equal mass $\sqrt n$, by sampling $\tilde\Theta(m_1)$ random
indices and cutting the sorted sampled values into groups of equal
size (we assume, for simplicity, that no value has mass more than
$\sqrt n$, so that no single-valued layer arises). We then partition
$[n]$ into $m_1$ stripes of $\sqrt n$ consecutive indices and sample
$\tilde\Theta(1)$ random indices in each stripe. A box is
\emph{marked} if it contains a sampled point and \emph{dense} if it
contains at least a $\beta$ fraction of the sampled points of its
stripe, for a threshold $\beta=\Theta(\eps/\kap)$. By sampling, a
dense box indeed holds a $\Theta(\beta)$ fraction of the $\sqrt n$
points of its stripe, so a stripe contains at most $d=O(1/\beta)$
dense boxes, and since a layer has mass $O(\sqrt n)$, a layer contains
at most $d$ dense boxes as well. In total we have made
$\tilde\Theta(m_1)$ queries.

Three facts follow. First, if more than $\kap m_1$ boxes are marked,
then the grid of marked boxes contains $\pi$ by Lemma~\ref{lem:MT},
and the sampled points in the marked boxes exhibit a $\pi$-appearance
(Observation~\ref{obs:gridpi}); the algorithm rejects. Second,
otherwise the points outside the dense boxes are few: a stripe whose
unmarked boxes together hold more than a $\beta$ fraction of its
points would, \whp, have a sampled point in one of them, and the at
most $\kap m_1$ marked non-dense boxes hold at most $O(\beta\sqrt n)$
points each, so altogether at most $O(\kap\beta n)\le\eps n/8$ points
lie outside dense boxes. Third, the dense boxes are discovered
\whp\ from the samples, and the algorithm knows, for every pair of
dense boxes, their relative position in the grid. We assume from now
on that the dense boxes have been identified correctly and that no
$\pi$-appearance was found among the sampled points.

\paragraph{Types of appearances.} Since $f$ is $\eps$-far from
$\pi$-free, Claim~\ref{claim:matching} gives a matching of $\eps n/4$
$\pi$-appearances, and discarding the appearances with a leg outside
the dense boxes leaves a matching $M$ of size at least $\eps n/8$ all
of whose legs lie in dense boxes. Every appearance of $M$ occupies, in
the grid, a configuration of at most $4$ dense boxes with some number
of components (Section~\ref{sec:prelim}), so $M$ splits as
$M=M_1\cup M_2\cup M_3\cup M_4$, where $M_i$ consists of the
appearances whose configurations have exactly $i$ components, and at
least one has size $\Omega(\eps n)$. We refer the reader to Figure~\ref{fig:configurations-3214}
for illustrations of various various configuration types being discussed in the following. 

Two counting facts are used repeatedly. A dense box $B$ lies in at
most $O(d^3)$ single-component configurations with at most $4$ boxes,
since a component is grown from $B$ by adding at most three boxes,
each directly connected to an earlier one, and a box is directly
connected to at most $2d$ dense boxes (those in its stripe and in its
layer); hence there are $O(d^3m_1)$ copies of single-component
configurations in the grid, and a dense box lies in constantly many
\emph{instances} (configuration, leg mapping) of each type. Since a box
holds at most $\sqrt n$ points, so at most $\sqrt n$ appearances of
the matching $M$ have a leg in it.

If $M_4\ne\emptyset$, nothing remains to be done: the four boxes of an
appearance in $M_4$ are nonempty dense boxes in distinct stripes and
distinct layers, ordered as $\pi$, so the grid of dense boxes contains
$\pi$ and the sampled points in these boxes form a $\pi$-appearance.
The remaining cases are handled ``in parallel'': the algorithm runs
the procedures of all cases below and rejects if any of them finds a
$\pi$-appearance; the analysis only needs that the procedure of the
case that actually holds succeeds. We describe the cases in the order
that exhibits the ideas, from a single component to many.

\vspace{0.2cm}
\noindent
{\bf Case 1: $|M_1|=\Omega(\eps n)$.} Assume first, for simplicity,
that a constant fraction of the appearances in $M_1$ lie in
single-box components; these appearances induce the same instance:
the pattern $\pi$ with all four legs in one box. The $\Omega(\eps n)$
appearances are distributed among the $O(m_1)$ dense boxes, so on
average a dense box contains $\Omega(\eps\sqrt n)$ of them, and since
no box contains more than $\sqrt n$, an $\Omega(\eps)$ fraction of the
dense boxes contain $\Omega(\eps\sqrt n)$ appearances each. The
algorithm picks $O(1/\eps)$ random dense boxes and queries all
$\sqrt n$ indices of the stripe of each; \whp\ one of them contains a
$\pi$-appearance, which is found by exhaustive search. This costs
$O(\sqrt n/\eps)$ queries.

The same holds when the appearances of $M_1$ lie in single-component
configurations with two, three or four boxes: there are then several
possible instances through a box (which boxes form the component, and
which legs go to which box), but only constantly many, so the instance
carrying the most appearances still carries $\Omega(\eps n)$ of them,
and the argument above applies to it, with the stripes of all boxes
of the component queried in full.

It is instructive to reformulate this case in the language of
Section~\ref{sec:nutshell}. Rather than sampling a dense \emph{box},
sample a random \emph{index} $i\in[n]$: with probability
$\Omega(\eps)$ it is the first leg of an appearance of $M_1$ (an
\emph{anchor}), and then the box containing $(i,f(i))$ and the
constantly many components through it are exactly the places where
that appearance lives. Querying the stripes of these boxes finds a
$\pi$-appearance. In the one-level setting the two formulations are
equivalent; in the hierarchical algorithm only the second one
survives, because an anchor can be followed through all levels of the
grid at once, whereas a box sampled at one level says nothing about the
next.

\vspace{0.2cm}
\noindent
{\bf Case 2: $|M_3|=\Omega(\eps n)$.} Assume first that a constant
fraction of the appearances in $M_3$ lie in copies of one
configuration $\calC$ with three single-box components $B_1,B_2,B_3$,
in which $B_1$ holds the legs $1,2$ of the appearance (the values
$3,2$ of $\pi$) and $B_2,B_3$ hold the legs $3$ and $4$, respectively.
Restricted to $B_1$, such an appearance is a $(2,1)$-appearance.
The appearances are index-disjoint, so for every dense box $B$ the
appearances of this type with legs $1,2$ in $B$ form a matching of
$(2,1)$-appearances inside $B$; as there are $O(m_1)$ dense boxes and
$\Omega(\eps n)$ appearances, some dense box $B$ holds
$\Omega(\eps\sqrt n)$ of them, i.e.\ $B$ is $\Omega(\eps)$-far from
$(2,1)$-free. Moreover, any one of these appearances supplies dense
boxes $B_2,B_3$ which, together with $B$, form a copy of $\calC$. By
Observation~\ref{obs:combine}, \emph{any} $(2,1)$-appearance in $B$
together with any point of $B_2$ and any point of $B_3$ is a
$\pi$-appearance; the configuration takes care of the index and value
orders between the components.

This suggests the test: for every dense box $B$ that lies in a copy of
$\calC$ (a condition that is checked on the grid, without queries), run
a monotonicity tester, i.e.\ a $(2,1)$-freeness tester with distance
parameter $\Theta(\eps)$, on $f$ restricted to the points of $B$;
this takes $O(\log n/\eps)$ queries per box, hence $\tilde O(m_1)$ in
total. The box $B$ above is one of those tested, and when a
$(2,1)$-appearance is found in it, the sampled points of $B_2,B_3$
complete it to a $\pi$-appearance. Note that we test \emph{all}
candidate boxes: the analysis guarantees the existence of a good box
$B$, but the algorithm has no way of sampling it with reasonable
probability, as opposed to Case~1, where a constant fraction of the
boxes were good. We can afford this here because the test for the
shorter pattern is cheap.

The same argument applies to every three-component configuration, also
when the component holding two legs consists of two boxes (sharing a
stripe or a layer): the restricted problem is then to find a
$(2,1)$-appearance with the first leg in one prescribed box and the
second leg in the other, which is again a monotonicity-type test
\cite[Lemma~5.5]{NV24}. This is the first appearance of the
\emph{generalized} problem of Section~\ref{sec:prelim}: a shorter
pattern with a prescribed leg mapping into the boxes of a component.

\vspace{0.2cm}
\noindent
{\bf Case 3: $|M_2|=\Omega(\eps n)$, with one component holding
three legs.} Assume that a constant fraction of the appearances in
$M_2$ lie in copies of a configuration $\calC$ of two single-box
components $B_1<B_2$, where $B_1$ holds the legs $1,2,3$ (the values
$3,2,1$ of $\pi$) and $B_2$ holds the leg $4$. Exactly as in Case~2,
some dense box $B$ is $\Omega(\eps)$-far from $(3,2,1)$-free and lies
in a copy of $\calC$, and any $(3,2,1)$-appearance in such a $B$
together with any point of its partner $B_2$ is a $\pi$-appearance.
The algorithm therefore tests every dense box that lies in a copy of
$\calC$ for $(3,2,1)$-freeness, which can be done with
$\mathrm{polylog}(n)$ queries per box \cite{NRRS19,BLW22}, so
$\tilde O(m_1)$ queries in total. When the component holding three
legs consists of two or three boxes, the restricted problem is to find
a $(3,2,1)$-appearance with a prescribed leg mapping, which is again
an instance of the generalized problem; for the purposes of this sketch
we take for granted that such instances of length $3$ can be solved
with $\mathrm{polylog}(n)$ queries.

\vspace{0.2cm}
\noindent
{\bf Case 4: $|M_2|=\Omega(\eps n)$, with two legs in each
component.} The last case is a configuration $\calC$ of two components
$D_1,D_2$ holding two legs each, say the legs $1,2$ in $D_1$ and the
legs $3,4$ in $D_2$, so that the restricted patterns are $(2,1)$ in
$D_1$ and $(1,2)$ in $D_2$. The new feature is that \emph{both}
components carry a nontrivial pattern, so we need a copy of $\calC$
in which $D_1$ is far from $(2,1)$-free \emph{and} $D_2$ is far from
$(1,2)$-free (with the appropriate leg mappings), simultaneously.
Such a copy exists, by a counting argument: call a dense component
\emph{good} for $D_1$ if it holds the legs $1,2$ of at least
$\tau\sqrt n$ appearances of this type, and similarly for $D_2$. There
are $O(d^3m_1)$ components, so the appearances with a non-good $D_1$
number at most $O(d^3m_1)\cdot\tau\sqrt n$, which is less than a
quarter of the type for $\tau=\Theta(\eps/d^3)$; likewise for
$D_2$. Hence some appearance of the type has both of its components
good, and its copy of $\calC$ is the one we need. (This is the
argument behind \cite[Claim~5.9]{NV24}.)

The algorithm tests \emph{every} dense component $D$, for every
pattern $\nu\in\Sk{2}$ and every leg mapping $\phi$ of $\nu$ into the
boxes of $D$, for a $\phi$-legged $\nu$-appearance; these are
monotonicity-type tests costing $O(\log n/\tau)$ queries each, and
there are $O(d^3m_1)$ components and constantly many $(\nu,\phi)$ per
component, so the total is $\tilde O(m_1)$. It then looks, on the grid
and without further queries, for a pair of components in which
appearances were found and which form a copy of $\calC$ with the right
leg mappings; by Observation~\ref{obs:combine} the two appearances
combine into a $\pi$-appearance. The good copy guarantees that such a
pair is found. As in Case~2, the existence of one good copy does not
make a \emph{random} copy good, so all components are tested.

\paragraph{What the sketch shows, and what it does not.} The four
cases exhaust the possibilities, and altogether use
$\tilde O(\sqrt n)$ queries. In all cases the algorithm reduces the
search for $\pi$ to searches for shorter patterns with prescribed leg
positions, each inside a component of constantly many boxes, and
combines the results by Observation~\ref{obs:combine}. Testing
\emph{all} components for the shorter patterns is affordable because a
test for a shorter pattern is much cheaper than the whole task; in the
recursive algorithm this is the side-recursion, and the same
affordability argument (the cost of the shorter problems, multiplied by
the number of components at hand, is below the target complexity) is
what makes it work. The only expensive step is Case~1, where the
pattern does not get shorter and the algorithm resorts to querying a
box of $\sqrt n$ points in full. To get below $\sqrt n$ one must
instead grid the box further and continue inside it with the
\emph{same} pattern, which is the self-recursion. The grid then has
many levels, and the issue becomes how to measure the amount of
matching carried by an instance in a way that does not deteriorate as
the recursion descends; this is the subject of
Sections~\ref{sec:flags} and~\ref{sec:search}, and it was outlined in
Sections~\ref{sec:nutshell} and~\ref{sec:techniques}.



\section{Bounding the loss of mass during gridding}\label{sec:flags}

In the hierarchical grid here, density already bounds the number of \emph{dense} boxes per stripe and per multi-valued layer by $d$ (Claim~\ref{claim:stripes}(c)); what must be bounded is the number of points that fall into \emph{non-dense} candidate boxes, i.e.\ the points that stop surviving at a refinement. The Marcus--Tardos theorem is used for this purpose, three times per refinement and locally.

\subsection{Successful submatrices}
Fix a level $j\in[h]$. Recall that a level-$j$ box is marked if it is a candidate box (its parent is dense) containing a sampled point of its stripe. Three types of $0/1$ matrices are formed from the marked level-$j$ boxes.

\begin{figure}[htbp]
\centering
\begin{tikzpicture}[x=0.47cm,y=0.47cm,font=\small]
\foreach \x/\y in {3/0,3/3,0/3}
  \fill[blue!12] (\x,\y) rectangle ++(3,3);
\draw[gray!45,thin,xstep=0.47cm,ystep=0.47cm] (0,0) grid (9,9);
\draw[thick,xstep=1.41cm,ystep=1.41cm] (0,0) grid (9,9);
\foreach \x/\y in {3/0,3/2,4/1,3/3,4/5,5/3,5/4,0/3,1/3,2/5}
  \fill[black!75] (\x+0.5,\y+0.5) circle (2pt);
\draw[blue!75!black,very thick] (3,3) rectangle (6,6);
\foreach \x/\p in {1.5/P_1,4.5/P,7.5/P_3}
  \node[above] at (\x,9) {$\p$};
\foreach \y/\r in {1.5/R_1,4.5/R,7.5/R_3}
  \node[left] at (0,\y) {$\r$};
\foreach \x/\i in {3.5/1,4.5/2,5.5/3}
  \node[below,font=\scriptsize] at (\x,0) {$X_\i$};
\foreach \y/\i in {3.5/1,4.5/2,5.5/3}
  \node[right,font=\scriptsize] at (9,\y) {$Y_\i$};
\node[align=center] at (4.5,-1.7) {Refined grid};
\begin{scope}[shift={(12,6.6)}]
 \node[above] at (1.5,2.7) {$A_P$};
 \foreach \x/\y/\v in {0/0/1,1/0/1,2/0/0,0/1/1,1/1/1,2/1/1}{
   \ifnum\v=1\fill[blue!18] (\x,\y) rectangle ++(1,1);\fi
   \node at (\x+0.5,\y+0.5) {\v};}
 \draw[xstep=0.47cm,ystep=0.47cm] (0,0) grid (3,2);
 \foreach \x/\i in {0.5/1,1.5/2,2.5/3} \node[above,font=\scriptsize] at (\x,2) {$X_\i$};
 \node[left] at (0,0.5) {$R_1$};\node[left] at (0,1.5) {$R$};
\end{scope}
\begin{scope}[shift={(18,5.6)}]
 \node[above] at (1,3.7) {$A_R$};
 \foreach \x/\y/\v in {0/0/1,1/0/1,0/1/0,1/1/1,0/2/1,1/2/1}{
   \ifnum\v=1\fill[blue!18] (\x,\y) rectangle ++(1,1);\fi
   \node at (\x+0.5,\y+0.5) {\v};}
 \draw[xstep=0.47cm,ystep=0.47cm] (0,0) grid (2,3);
 \node[above] at (0.5,3) {$P_1$};\node[above] at (1.5,3) {$P$};
 \foreach \y/\i in {0.5/1,1.5/2,2.5/3} \node[left] at (0,\y) {$Y_\i$};
\end{scope}
\begin{scope}[shift={(14.5,0)}]
 \node[above] at (1.5,3.7) {$A_{P,R}$};
 \foreach \x/\y/\v in {0/0/1,1/0/0,2/0/1,0/1/0,1/1/0,2/1/1,0/2/0,1/2/1,2/2/0}{
   \ifnum\v=1\fill[blue!18] (\x,\y) rectangle ++(1,1);\fi
   \node at (\x+0.5,\y+0.5) {\v};}
 \draw[xstep=0.47cm,ystep=0.47cm] (0,0) grid (3,3);
 \foreach \x/\i in {0.5/1,1.5/2,2.5/3} \node[above,font=\scriptsize] at (\x,3) {$X_\i$};
 \foreach \y/\i in {0.5/1,1.5/2,2.5/3} \node[left] at (0,\y) {$Y_\i$};
\end{scope}
\end{tikzpicture}
\caption{The three matrices associated with a parent stripe $P$, a
 multi-valued parent layer $R$, and their dense parent box $\operatorname{box}(P,R)$
 (outlined). Thick grid lines delimit parent boxes, shaded parent boxes are dense,
 and dots indicate marked child boxes. In $A_P$ we take the Boolean OR over
 child layers within each relevant parent box; in $A_R$ we take the Boolean OR
 over child stripes. The matrix $A_{P,R}$ records individual marked child boxes.
 The row for $R_3$ and the column for $P_3$ are omitted from $A_P$ and $A_R$,
 respectively, because the corresponding parent boxes are not dense.
 Rows are displayed in increasing value order from bottom to top.}
\label{fig:occupancy-matrices}
\end{figure}
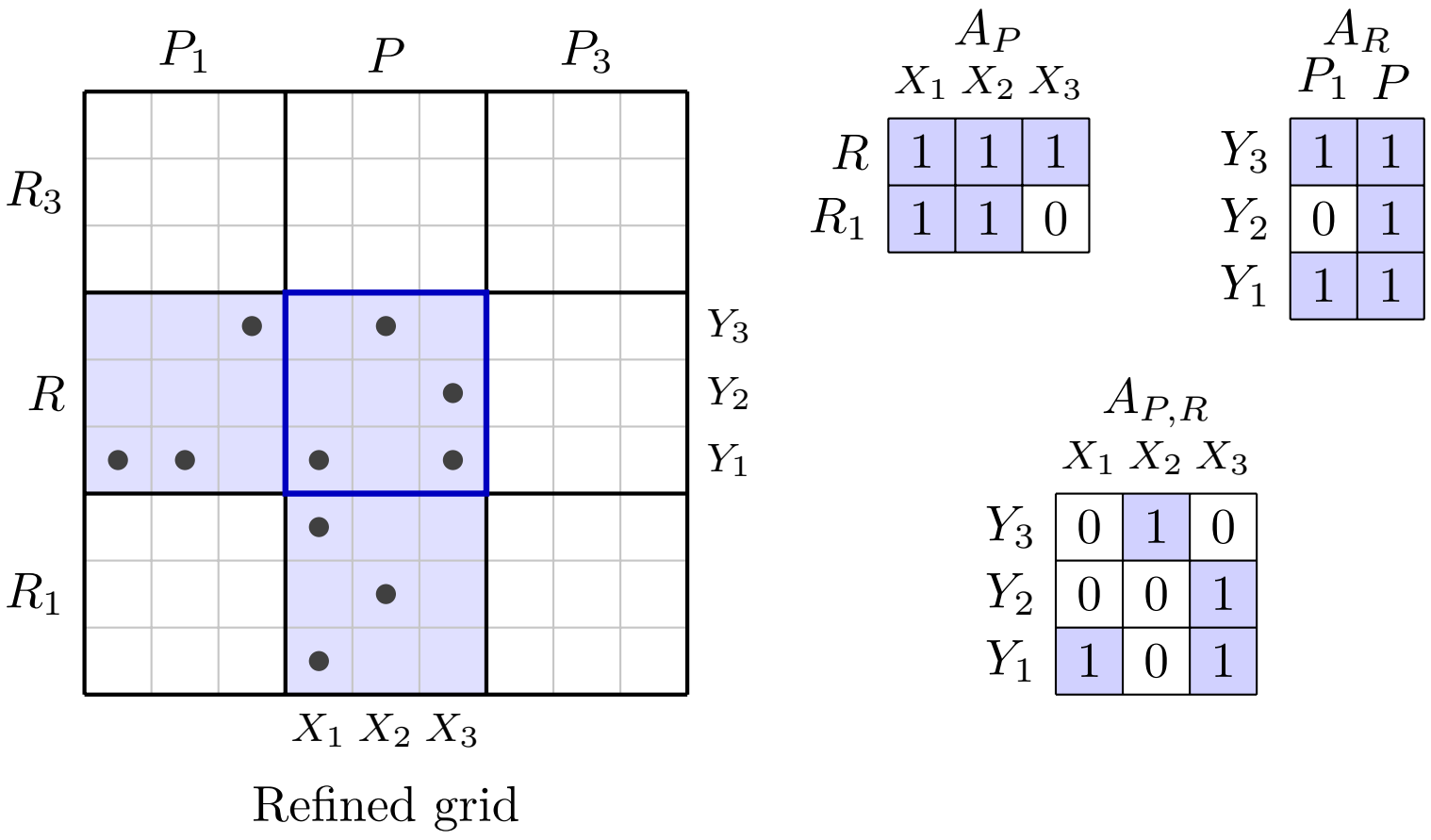

\begin{enumerate}[label=(\roman*)]
\item For a level-$(j-1)$ stripe $P$, the matrix $A_P$ has a column for each of the $m$ children $X$ of $P$ and a row for each level-$(j-1)$ layer $R$ such that $\bx(P,R)$ is dense (at most $d$ rows); $A_P[X,R]=1$ if some child $Y$ of $R$ has $\bx(X,Y)$ marked.
\item For a multi-valued level-$(j-1)$ layer $R$, the matrix $A_R$ has a column for each level-$(j-1)$ stripe $P$ such that $\bx(P,R)$ is dense (at most $d$ columns) and a row for each child $Y$ of $R$; $A_R[P,Y]=1$ if some child $X$ of $P$ has $\bx(X,Y)$ marked.
\item For a dense level-$(j-1)$ box $\bx(P,R)$, the matrix $A_{P,R}$ has a column for each child $X$ of $P$ and a row for each child $Y$ of $R$; $A_{P,R}[X,Y]=1$ if $\bx(X,Y)$ is marked.
\end{enumerate}
In words: $A_P$ records, for the $m$ child stripes of $P$ and the at
most $d$ dense boxes of $P$, which refined cells contain a marked box;
$A_R$ does the same for the children of the layer $R$ and the at most
$d$ dense boxes of $R$; and $A_{P,R}$ is the matrix of marked
children of the single dense box $\bx(P,R)$. See Figure~\ref{fig:occupancy-matrices} for an illustration.

 A stripe $P$, a layer $R$, or a box $\bx(P,R)$ is \emph{successful}
 if its matrix contains the permutation matrix of $\pi$. A
 single-valued layer has one child and is never successful.

 Recall that the grid is hypothetical: a successful stripe, layer or
 box is discovered only when the algorithm evaluates its matrix, and
 then the algorithm can stop, having found $\pi$
 (Observation~\ref{obs:flag}). The analysis below therefore assumes
 that the relevant stripes, layers and boxes are unsuccessful, so that by
 Lemma~\ref{lem:MT} each of their matrices has a number of ones that is
 linear (in $m,d$) rather than quadratic.

\begin{observation}\label{obs:flag}
If $P$, $R$ or $\bx(P,R)$ is successful, then $f$ has a $\pi$-appearance among the points sampled in the children of $P$, respectively in the children of the stripes of $U_R$, and the algorithm can output it after evaluating the corresponding matrix.
\end{observation}

\begin{proof}
Every $1$-entry of each matrix is witnessed by a sampled point, in the stripe and layer represented by its column and row. Entries forming the permutation matrix of $\pi$ lie in distinct stripes and distinct layers with the orders prescribed by $\pi$, so the witnessing points form a $\pi$-appearance by Observation~\ref{obs:gridpi}.
\end{proof}

Let $H_j$ be the set of marked level-$j$ boxes $\bx(X,Y)$ whose parent
stripe $P$, parent layer $R$ and parent box $\bx(P,R)$ are all
unsuccessful, and let $F_j\subseteq[N]$ be the set of indices $i$ such that $(i,f(i))$ lies in a dense level-$(j-1)$ box $\bx(P,R)$ with $P$, $R$ or $\bx(P,R)$ successful.
Thus $F_j$ consists of \emph{all} points of dense level-$(j-1)$ boxes
that are incident to a successful stripe, layer or box; they are
excluded from the loss count below because, if there are many of
them, the algorithm finds $\pi$ (Claim~\ref{claim:survive}).
\begin{claim}\label{claim:Hj}
On $\calE$, $|H_j|\le K m^j$ for every $j\in[h]$, where $K=10\kap^2$.
\end{claim}

\begin{proof}
Let $\calP_1$ be the set of pairs $(X,R)$ of a level-$j$ stripe $X$ and a level-$(j-1)$ layer $R$ such that some $\bx(X,Y)\in H_j$ has $Y\subseteq R$, and let $\calP_2$ be the set of pairs $(P,Y)$ of a level-$(j-1)$ stripe $P$ and a level-$j$ layer $Y$ such that some $\bx(X,Y)\in H_j$ has $X\subseteq P$. For a level-$(j-1)$ stripe $P$, the pairs $(X,R)\in\calP_1$ with $X\subseteq P$ are $1$-entries of $A_P$, and $P$ is unsuccessful, so $A_P$ avoids $\pi$ and, by the rectangular form of Lemma~\ref{lem:MT}, has fewer than $\kap\max\{m,d\}=\kap m$ ones. Hence $|\calP_1|\le\kap m\cdot m^{j-1}=\kap m^j$.

For a multi-valued level-$(j-1)$ layer $R$ with $c_R$ children, the pairs $(P,Y)\in\calP_2$ with $Y\subseteq R$ are $1$-entries of $A_R$, which avoids $\pi$ and has fewer than $\kap\max\{d,c_R\}\le\kap(d+c_R)$ ones. For a single-valued $R$, the pairs $(P,R)\in\calP_2$ correspond to distinct dense boxes $\bx(P,R)$. Summing over all level-$(j-1)$ layers and using Claims~\ref{claim:layers}(c) and~\ref{claim:stripes}(c) and $d\le m$,
\[
|\calP_2|\le \kap\big(d\,|\calL_{j-1}|+|\calL_j|\big)+d\,m^{j-1}\le \kap(4dm^{j-1}+4m^j)+dm^{j-1}\le 9\kap m^j .
\]
Finally, for a dense unsuccessful $\bx(P,R)$ let $u_{P,R}$ be the number of children $X$ of $P$ with $(X,R)\in\calP_1$ and $v_{P,R}$ the number of children $Y$ of $R$ with $(P,Y)\in\calP_2$. The boxes of $H_j$ inside $\bx(P,R)$ are $1$-entries of the submatrix of $A_{P,R}$ on these $u_{P,R}$ columns and $v_{P,R}$ rows, which avoids $\pi$; so there are fewer than $\kap(u_{P,R}+v_{P,R})$ of them. Every box of $H_j$ lies in a dense unsuccessful parent box, $\sum_{P,R}u_{P,R}=|\calP_1|$ and $\sum_{P,R}v_{P,R}=|\calP_2|$, whence $|H_j|\le\kap(\kap m^j+9\kap m^j)=10\kap^2m^j$.
\end{proof}

\subsection{The loss at one refinement}
Let $\Loss_j$ be the set of indices $i\notin F_j$ such that $(i,f(i))$
lies in a dense level-$(j-1)$ box but not in a dense level-$j$
box. These are the points that stop surviving at refinement $j$
without being incident to a successful box.

\begin{claim}[Loss at one level]\label{claim:loss}
On $\calE$, $|\Loss_j|\le\delta N$ for every $j\in[h]$.
\end{claim}

\begin{proof}
Call a level-$j$ stripe $X$ \emph{heavy} if it contains more than $d$ boxes of $H_j$. By Claim~\ref{claim:Hj} there are at most $Km^j/d$ heavy stripes, and we charge all their $\mu_j$ indices to the loss: at most $KN/d\le K\beta N/4$ indices in total, using $d\ge4/\beta$.

Let $X$ be a non-heavy stripe with parent $P$ and consider the union
$W$ of the following candidate sets of $X$: (1) the at most $d$ boxes
of $H_j$ in $X$; (2) for every dense $\bx(P,R)$ with $P$, $R$ or
$\bx(P,R)$ successful, the set $\{i\in X:f(i)\in R\}$ (at most $d$
sets); (3) the set of indices of $X$ in no dense $\bx(P,R)$. Every
sampled index $q\in\calQ_X$ lies in $W$: if $(q,f(q))$ is in no dense
parent box, it is in (3); if it is in a dense parent box incident to a
successful box, it is in (2); otherwise the candidate box $\bx(X,Y)$ containing it is marked with unsuccessful $P$, $R$, $\bx(P,R)$, so it is in (1). Thus the sample fraction of $W$ is $1$, and by Claim~\ref{claim:stripes}(a) $|W|\ge(1-\beta/4)\mu_j$. The points of $X$ in dense unsuccessful parent boxes that lie in \emph{unmarked} candidate boxes are outside $W$, so there are at most $\beta\mu_j/4$ of them; over all stripes, at most $\beta N/4$.

The remaining points of $\Loss_j$ lie in marked but non-dense boxes with unsuccessful $P$, $R$, $\bx(P,R)$, i.e.\ in boxes of $H_j$ that are not dense. Such a box has sample fraction below $\beta$ and hence, by Claim~\ref{claim:stripes}(a), fewer than $5\beta\mu_j/4$ points. By Claim~\ref{claim:Hj} these contribute at most $Km^j\cdot5\beta\mu_j/4=5K\beta N/4$.

Altogether $|\Loss_j|\le N\beta(K/4+1/4+5K/4)\le 2K\beta N=\delta N$ by the choice $\beta=\delta/(2K)$.
\end{proof}

\subsection{Success-Test  and the surviving matching}\label{sec:probes}
Recall that $F_j$ is the set of indices in dense level-$(j-1)$ boxes
incident to a successful stripe, layer or box. Let
$\calF=\bigcup_{j\in[h]}F_j$. The algorithm detects a large $\calF$ by
sampling indices and evaluating the matrices along their chains of ancestors.

\begin{algorithmbox}{$\Probe$}\label{alg:probe}
\item Sample $t_F=\lceil(4/\alpha)\log^2N\rceil$ indices $i\in[N]$ independently and uniformly at random.
\item For every sampled $i$ and every level $j\in[h]$: let $P$ be the level-$(j-1)$ stripe containing $i$; compute $\Rows_{j-1}(P)$ and let $R$ be the level-$(j-1)$ layer with $\bx(P,R)$ dense and $f(i)\in R$, if any. Evaluate the matrices $A_P$, $A_R$ (if $R$ is multi-valued) and $A_{P,R}$, and output a $\pi$-appearance if one of them contains $\pi$ (Observation~\ref{obs:flag}).
\end{algorithmbox}

Evaluating $A_P$ requires $\Rows_{j-1}(P)$, the children of each of its at most $d$ layers $R$ (via $\Cols_{j-1}(R)$ and $\calQ_R$), and the samples $\calQ_X$ of the $m$ children of $P$; evaluating $A_R$ requires in addition the samples of the children of the at most $d$ stripes of $U_R$; $A_{P,R}$ is a submatrix of the information already gathered. The cost of one probe is therefore at most $h\big(V_{j-1}+d(U_{j-1}+s_R)+dms_X\big)$, polynomial in $k\kap\log n/\eps$.

\begin{claim}\label{claim:survive}
Let $M$ be a matching of $\pi$-appearances of size at least $\alpha N$ in the padded function. On $\calE$, at least one of the following holds.
\begin{enumerate}[label=(\alph*)]
\item $|\calF|\ge\alpha N/4$, and $\Probe$ outputs a $\pi$-appearance with probability at least $1-N^{-\log N}$.
\item The submatching $M'\subseteq M$ of appearances all of whose legs survive has size at least $\alpha N/2$.
\end{enumerate}
\end{claim}

\begin{proof}
  If $|\calF|\ge\alpha N/4$, a uniformly random index lies in $\calF$
  with probability at least $\alpha/4$, and a sampled $i\in F_j$ is
  detected at level $j$ of Step~2, since its dense parent box is
  incident to a successful box that Step~2 evaluates. The probability that none of $t_F$ samples lies in $\calF$ is at most $(1-\alpha/4)^{t_F}\le e^{-\log^2N}$. Otherwise $|\calF|<\alpha N/4$, and by Claim~\ref{claim:loss} the number of points that stop surviving without being in $\calF$ is at most $h\delta N=\alpha N/4$. A point of $\calF$ or of $\bigcup_j\Loss_j$ lies in at most one appearance of the matching $M$, so at most $\alpha N/2$ appearances of $M$ have a non-surviving leg.
\end{proof}

\begin{remark}
Claim~\ref{claim:loss} is the hierarchical counterpart of \cite[Claim~5.6]{NV24}, with two differences. First, the loss is bounded by $\delta N$ with respect to the \emph{whole} domain at every level, so that the losses of the $h$ levels add up to $\alpha N/4$; this is what allows $d=\Theta(k\kap^2\log n/(\eps\log\log n))$ and $h=\Theta(\log n/\log\log n)$ simultaneously. Second, no stripe or layer is deleted; the only points lost are those in non-dense boxes, and the Marcus--Tardos theorem is used to show that there are few \emph{marked} non-dense boxes and few stripes with many of them, rather than to bound the number of heavy stripes and layers.
\end{remark}

\section{The tester and its analysis}\label{sec:search}
In this section, we describe our tester formally (see Algorithm~\ref{alg:tester}), prove its correctness and bound its query complexity. 
Throughout this section we condition on the good event $\calE$ of the hierarchical gridding (see Definition~\ref{def:good-event-E}) and on alternative (b) of Claim~\ref{claim:survive}: there is a matching $M'$ of at least $\alpha N/2$ $\pi$-appearances all of whose legs survive the successive gridding refinements.

\subsection{Instances}\label{sec:instances}
\begin{definition}[Instance]\label{def:state}
  An \emph{instance} is a triple $(j,S,\phi)$ where
  $j\in\{0,\dots,h\}$ is a level, $\emptyset\ne S\subseteq[k]$ is a
  set of legs of $\pi$, and
  $\phi:S\to\{\text{dense level-}j\text{ boxes}\}$ is a leg mapping
  whose image $D=\phi(S)$ is a single component. An instance
  $(j,S,\phi)$ is an instance $(\nu,\phi,D)$ of the generalized
  testing problem of \cite[Definition~5.1]{NV24} with $\nu=\pi|_S$;
  Namely, the problem that either finds in $D$ a $\pi$-appearance, or
  a $\nu$ appearance that is consistent with $\phi$.    A
  \emph{witness} for the instance is a $\phi$-legged
  $\pi|_S$-appearance.

Let $\calO$ be a $\pi$-appearance all of whose legs survive, and let $\phi_j^\calO:[k]\to\{\text{dense level-}j\text{ boxes}\}$ map each leg to the level-$j$ box containing it. If $S$ is the set of legs in one component of the configuration $\phi^\calO_j([k])$, we say that $\calO$ \emph{induces} the instance $(j,S,\phi^\calO_j|_S)$. For a matching $\calM$ and $\rho>0$, an instance $(j,S,\phi)$ is \emph{$\rho$-supported by $\calM$} if at least $\rho\,\mu_j$ appearances of $\calM$ induce it.
\end{definition}

By Observation~\ref{obs:split}, if $\calO$ induces $(j,S,\phi)$ and $t\ge j$, then the legs in $S$ form a union of components of $\phi^\calO_t([k])$; in particular, for every $t\ge j$, $\calO$ induces the instances $(t,S_i,\phi^\calO_t|_{S_i})$ for the components $S_1,\dots,S_p$ of $\phi^\calO_t(S)$, and these have $\phi^\calO_t(s)\subseteq\phi(s)$ for all $s\in S$. Following \cite[Definition~5.2]{NV24}, a leg mapping $\psi$ of $S$ into level-$t$ boxes is \emph{$\phi$-consistent} if $\psi(s)\subseteq\phi(s)$ for every $s\in S$, i.e.\ $\psi(s)$ is a descendant of $\phi(s)$.

\begin{claim}[Counting instances]\label{claim:count}
Assuming $\calE$, the number of instances at level $j$ is at most $\Lambda\,m^j$, where $\Lambda=(4k^2d)^k$.
\end{claim}

\begin{proof}
There are at most $dm^j$ dense level-$j$ boxes (Claim~\ref{claim:stripes}(c)). Choose the box $\phi(\min S)$ among them; grow the component $\phi(S)$, which has at most $k$ boxes, by adding one directly connected box at a time---at most $k-1$ steps with at most $k\cdot 2d$ choices each, since the graph of dense boxes has maximum degree at most $2d$; choose $S\subseteq[k]$ and $\phi:S\to\phi(S)$ in at most $2^k k^k$ ways. In total at most $dm^j(2kd)^{k-1}2^kk^k\le(4k^2d)^km^j$.
\end{proof}

\subsection{The one-time normalization}
The next claim shows that there is a large submatching
$M^*$ of $M'$ such that every instance induced by an
appearance of $M^*$ at any level is supported by
sufficiently many appearances of $M^*$. Set
\[
\lambda=\frac{\alpha}{4\Lambda(h+1)}=\frac{\eps}{8k\,(4k^2d)^k\,(h+1)} .
\]

\begin{claim}[Supported matching]\label{claim:prune}
On $\calE$, there is a matching $M^*\subseteq M'$ of size at least $\alpha N/4$ such that every instance induced by any $\calO\in M^*$ at any level $j\in\{0,\dots,h\}$ is $\lambda$-supported by $M^*$.
\end{claim}

\begin{proof}
Start with $M^*=M'$ and repeat the following while possible: if some instance $(j,S,\phi)$ is induced by a positive number of appearances of the current $M^*$ that is smaller than $\lambda\mu_j$, remove all of them from $M^*$. When the process stops, every instance induced by a remaining appearance is induced by at least $\lambda\mu_j$ remaining appearances, i.e.\ is $\lambda$-supported by the final $M^*$. Each instance is charged at most once, because after its supporters are removed its support is zero, and supports never increase during the process. By Claim~\ref{claim:count} the total number of removed appearances is at most
\[
\sum_{j=0}^{h}\Lambda m^j\cdot\lambda\mu_j=\Lambda\lambda N(h+1)=\frac{\alpha N}{4},
\]
so $|M^*|\ge\alpha N/2-\alpha N/4$.
\end{proof}

The claim is the precise form of the ``one-time $d^k$ normalization'': the factor $(4k^2d)^k$ bounds the number of configuration copies and leg mappings through a box, exactly as in the proof of \cite[Claim~5.7]{NV24}, but it is paid once in $\lambda$, and the support bound $\lambda\mu_j$ is relative to the stripe size of the level, for all levels and all instances simultaneously. The additional factor $h+1$ is the union bound over the levels. Note that nothing in the claim refers to the size of a region: an instance $(j,S,\phi)$ with $|\phi(S)|=t$ boxes has an index domain of size $t\mu_j\le k\mu_j$, but its support is measured against $\mu_j$.

\subsection{The search procedure}\label{sec:alg}

For an instance $(j,S,\phi)$ let $a=\min S$ be its \emph{anchor leg}. Let
\[
T=\Big\lceil\frac{2}{\lambda}\log^2N\Big\rceil .
\]
For a level-$t$ stripe $X$ and $i\in X$, we write $B_t(i)$ for the dense level-$t$ box containing $(i,f(i))$ if there is one (it is found from $\Rows_t(X)$). A leg mapping $\psi'$ of $S$ into level-$(t+1)$ boxes, with components $S_1,\dots,S_p$, is \emph{consistent with $\pi$} if legs in different components lie in distinct stripes and in distinct layers (in particular not in the same single-valued layer), and the orders of these stripes and layers agree with the index order of the legs and with the order of their values under $\pi$; by Observation~\ref{obs:combine}, witnesses of the component instances of a consistent $\psi'$ combine into a $\psi'$-legged $\pi|_S$-appearance.

  We
  write $\AlgTest_\pi(\nu,\phi,D,j)$ for the procedure finding the
  instance $(j,S,\phi)$, $\nu=\pi|_S$, $D=\phi(S)$, as defined in Section~\ref{sec:instances}.

\begin{algorithmbox}{$\AlgTest_\pi(\nu,\phi,D,j)$ for the instance $(j,S,\phi)$, $\nu=\pi|_S$, $D=\phi(S)$}\label{alg:search}
\item If $|S|=1$, sample $\lceil(4/\beta)\log^2N\rceil$ indices from $\St(\phi(a))$ and output the first sampled point lying in $\phi(a)$; output ``not found'' if there is none.
\item \textbf{Anchors.} Sample $T$ indices $i_1,\dots,i_T$ independently and uniformly from $\St(\phi(a))$.
\item \textbf{Descent.} For every sampled $i$ and every level $t=j,j+1,\dots,h$ such that $B_t(i)$ exists: enumerate all leg mappings $\psi:S\to\{\text{dense level-}t\text{ boxes}\}$ that are $\phi$-consistent, satisfy $\psi(a)=B_t(i)$, and whose image $\psi(S)$ is one component. For each such $\psi$:
\begin{enumerate}[label=(\alph*),leftmargin=1.6em]
\item \textbf{Bottom level.} If $t=h$, query all indices of $\bigcup_{s\in S}\St(\psi(s))$ and output a $\psi$-legged $\nu$-appearance if one exists.
\item \textbf{Split.} If $t<h$, compute $\Rows_{t+1}(X')$ for every child stripe $X'$ of every $\St(\psi(s))$, $s\in S$, and enumerate all $\psi$-consistent leg mappings $\psi'$ of $S$ into dense level-$(t+1)$ boxes with $p\ge2$ components $S_1,\dots,S_p$ that are consistent with $\pi$. For each such $\psi'$ call $\AlgTest_\pi(\pi|_{S_i},\psi'|_{S_i},\psi'(S_i),t+1)$ for $i\in[p]$, and if all $p$ calls return witnesses, combine them by Observation~\ref{obs:combine} and output the resulting $\psi'$-legged (hence $\phi$-legged) $\nu$-appearance.
\end{enumerate}
\item Output ``not found''.
\end{algorithmbox}

Every output of Algorithm~\ref{alg:search} is a $\phi$-legged $\nu$-appearance: in Step~3(a) it is found by exhaustive search among queried points, and in Step~3(b) it is assembled from witnesses of the component instances, whose leg mappings refine $\phi$, with cross-component orders enforced by consistency with $\pi$. In Step~3, a $\psi$ as required has all its boxes within distance $|S|-1$ of $B_t(i)$ in the graph of dense level-$t$ boxes, so the enumeration needs only the lists $\Rows_t$ and $\Cols_t$ of boxes in that neighborhood.

\subsection{Correctness}
\begin{claim}[Search success]\label{claim:search}
On $\calE$, let $M^*$ be as in Claim~\ref{claim:prune} and let $(j,S,\phi)$ be an instance induced by some appearance of $M^*$. Then $\AlgTest_\pi(\pi|_S,\phi,\phi(S),j)$ outputs a $\phi$-legged $\pi|_S$-appearance with probability at least $1-|S|^{k}\,N^{-\log N}$.
\end{claim}

\begin{proof}
By induction on $|S|$. If $|S|=1$, the box $\phi(a)$ is dense, so a uniform index of $\St(\phi(a))$ lies in it with probability at least $3\beta/4$ (Claim~\ref{claim:stripes}(b)), and Step~1 fails with probability at most $(1-3\beta/4)^{(4/\beta)\log^2N}\le N^{-\log N}$.

Let $|S|\ge2$. The instance is $\lambda$-supported, so at least $\lambda\mu_j$ appearances of $M^*$ induce it, and their $a$-legs are distinct indices of $\St(\phi(a))$ (the appearances are index-disjoint and their $a$-legs lie in $\phi(a)$). Hence a uniform index of $\St(\phi(a))$, which has $\mu_j$ indices, is the $a$-leg of a supporting appearance with probability at least $\lambda$, and the probability that none of the $T$ anchors is such a leg is at most $(1-\lambda)^T\le e^{-2\log^2N}\le N^{-\log N}$. Fix an anchor $i$ that is the $a$-leg of a supporting appearance $\calO\in M^*$.

All legs of $\calO$ survive, so for every $t\ge j$ the leg mapping $\psi_t=\phi^\calO_t|_S$ maps $S$ into dense level-$t$ boxes, is $\phi$-consistent, and satisfies $\psi_t(a)=B_t(i)$, the box containing the $a$-leg $(i,f(i))$. Let $t^*$ be the largest $t\le h$ such that $\psi_t(S)$ is one component; $t^*\ge j$ since $\psi_j=\phi$. By Observation~\ref{obs:split} the components of $\psi_t(S)$ only split as $t$ grows, so $\psi_t(S)$ is one component for all $j\le t\le t^*$ and has at least two components for $t>t^*$. The enumeration of Step~3 at level $t^*$ includes $\psi=\psi_{t^*}$.

If $t^*=h$, Step~3(a) queries all indices of $\bigcup_{s\in S}\St(\psi_h(s))$, which contain the legs of $\calO$ in $S$; these legs form a $\psi_h$-legged $\pi|_S$-appearance, so Step~3(a) outputs a witness.

If $t^*<h$, then $\psi'=\psi_{t^*+1}$ is $\psi_{t^*}$-consistent, has $p\ge2$ components $S_1,\dots,S_p$, and is consistent with $\pi$ because the legs of $\calO$ realize it: legs of $\calO$ in different components lie in distinct stripes and distinct layers (two legs in the same stripe or multi-valued layer would be directly connected, and two legs in the same single-valued layer would have equal values), with the orders of $\calO$. So Step~3(b) enumerates $\psi'$ and calls $\AlgTest_\pi$ on the instances $(t^*+1,S_i,\psi'|_{S_i})$, $i\in[p]$. Each of these is induced by $\calO$: by Observation~\ref{obs:split} applied to the instance $(j,S,\phi)$ induced by $\calO$, the legs of $S$ form a union of components of $\phi^\calO_{t^*+1}([k])$, so the components of $\psi'(S)=\phi^\calO_{t^*+1}(S)$ are components of $\phi^\calO_{t^*+1}([k])$. Hence each $(t^*+1,S_i,\psi'|_{S_i})$ is $\lambda$-supported by $M^*$ (Claim~\ref{claim:prune}) with $|S_i|<|S|$, and by the induction hypothesis the $i$-th call fails with probability at most $|S_i|^kN^{-\log N}$. The calls use fresh randomness, so the probability that the anchor step or one of these $p\le k$ calls fails is at most $N^{-\log N}(1+\sum_i|S_i|^k)\le |S|^kN^{-\log N}$, using $1+\sum_i|S_i|^k\le|S|^k$ for $p\ge2$ and $|S|\ge2$. If none fails, Step~3(b) outputs a witness for the chosen $\psi'$ (or the algorithm has already output a witness earlier).
\end{proof}

Observe that the descent in Step~3 is deterministic given the anchor, and that the only place where randomness and a support threshold enter is the sampling of the anchors in Step~2 of each call. There are at most $k-1$ nested calls along any branch of the recursion, since $|S|$ decreases at each split; this is the ``side-recursion''. The ``self-recursion'' of \cite{NV24}---the same pattern on a region a factor $m$ smaller---has become the loop over $t$ in Step~3, which involves no sampling, no distance parameter and no normalization.

\subsection{The tester}
\begin{algorithmbox}{$\pi$-freeness tester}\label{alg:tester}
\item If $n\le(k\kap\log n/\eps)^{c_0k^2}$, for the absolute constant $c_0$ of Lemma~\ref{lem:query} (in particular whenever $d>m$ or $\log n<2564k^2$), query all of $[n]$, reject if a $\pi$-appearance is found and accept otherwise.
\item Fix the parameters of Section~\ref{sec:params} and the random streams of Section~\ref{sec:local}.
\item Run $\Probe$ (Algorithm~\ref{alg:probe}). If it outputs a $\pi$-appearance, reject.
\item Run $\AlgTest_\pi(\pi,\phi_0,\bx([N],\R),0)$ for the instance $(0,[k],\phi_0)$, where $\phi_0$ maps every leg to the level-$0$ box. If it outputs a $\pi$-appearance, reject; otherwise accept.
\item Throughout Steps~3--4: stop and accept if the number of queries exceeds the bound of Lemma~\ref{lem:query}.
\end{algorithmbox}

\begin{proof}[Proof of Theorem~\ref{thm:main}]
The tester rejects only after finding a $\pi$-appearance, which it verifies from queried values, so it accepts every $\pi$-free function. Let $f$ be $\eps$-far from $\pi$-free, let $M$ be a matching of $\pi$-appearances of size at least $\eps n/k\ge\alpha N$ (Claim~\ref{claim:matching}), and condition on $\calE$, which has probability at least $1-N^{-\log N}$. By Claim~\ref{claim:survive}, either $\Probe$ finds a $\pi$-appearance with probability at least $1-N^{-\log N}$, or a matching $M'$ of surviving appearances of size at least $\alpha N/2$ exists; in the latter case Claim~\ref{claim:prune} provides $M^*\ne\emptyset$, every $\calO\in M^*$ induces the instance $(0,[k],\phi_0)$, and by Claim~\ref{claim:search} the call in Step~4 outputs a $\pi$-appearance with probability at least $1-k^kN^{-\log N}$. Lemma~\ref{lem:query} shows that, on $\calE$, the query bound of Step~5 is never exceeded. Hence an $\eps$-far function is rejected with probability at least $1-o(1)\ge2/3$, and the query complexity is as stated.
\end{proof}

\begin{remark}[Erasures]
The analysis starts from a matching of size $\alpha N$ in the non-erased points and never uses that the erased indices are few, so the tester is an $\alpha'$-erasure-resilient tester in the sense of \cite[Definition~2.8]{NV24} for every $\alpha'\in[0,1)$, with the distance measured as there.
\end{remark}

\subsection{Query complexity}\label{sec:query}

Let $\gamma=k\kap\log n/\eps$. By Section~\ref{sec:params}, $m\le4\gamma^2$, $h\le\log_2n+1\le\gamma$, $\kap\le\gamma$, and
\[
d=\Big\lceil\frac4\beta\Big\rceil=\Big\lceil\frac{64khK}{\eps}\Big\rceil\le 641\,\frac{k\kap^2h}{\eps}\le 641\,\gamma^3,
\]
so $\beta^{-1}\le d$, $s_X=O(d\beta^{-2}\log^2N)=O(\gamma^{11})$ and $s_R=O((dm)^2\log^2N)=O(\gamma^{12})$. The recurrences of Section~\ref{sec:local} give $U_j=O(h(s_R+dms_X))=O(\gamma^{17})$ and $V_j=O\big(h(d(U_{j-1}+s_R)+s_X)\big)=O(\gamma^{21})$ for all $j\le h$. We write $U=\max_jU_j$ and $V=\max_jV_j$.

\begin{lemma}\label{lem:query}
There is an absolute constant $c_0$ such that, on $\calE$, Algorithm~\ref{alg:tester} makes at most $\gamma^{c_0k^2}$ queries.
\end{lemma}

\begin{proof}
\emph{Probes.} $\Probe$ makes $t_F=O(\log^2N/\alpha)=O(\gamma^3)$ probes, each costing at most $h\big(V+d(U+s_R)+dms_X\big)=O(\gamma^{25})$ queries (Section~\ref{sec:probes}), in total $O(\gamma^{28})$.

\emph{One call of $\AlgTest_\pi$, excluding its recursive calls.} Step~1 costs $O(\beta^{-1}\log^2N)=O(\gamma^5)$. Step~2 samples $T=\lceil(2/\lambda)\log^2N\rceil$ anchors, where
\[
\lambda^{-1}=\frac{8k(4k^2d)^k(h+1)}{\eps}\le 8\cdot(2564\,k^2\gamma^3)^k\cdot 2\gamma\cdot\frac{k}{\eps}\le \gamma^{6k}
\]
for $\gamma\ge 2564\,k^3$, which holds when $\log n\ge2564k^2$ (recall $k\ge2$, $k/\eps\le\gamma$ and $\gamma\ge k\log n$). So $T\le \gamma^{6k+3}$, and Step~3 runs over at most $T(h+1)\le \gamma^{6k+5}$ pairs $(i,t)$. For each pair, locating $B_t(i)$ costs $V$; the boxes within distance $|S|-1\le k-1$ of $B_t(i)$ in the graph of dense level-$t$ boxes number at most $(2d+1)^{k-1}$, and their lists $\Rows_t$ and $\Cols_t$ cost at most $(2d+1)^{k-1}(U+V)$; the number of leg mappings $\psi$ enumerated is at most $(2kd)^{k-1}k^k$ (Claim~\ref{claim:count} with the anchor box fixed). For each $\psi$, Step~3(a) costs at most $k\mu_h\le km$ queries, and Step~3(b) costs at most $km$ calls of $\Rows_{t+1}$, i.e.\ $kmV$ queries, after which the enumeration of $\psi'$ is free of queries. Hence the queries of one call, excluding recursive calls, number at most
\[
q\le \gamma^5+\gamma^{6k+5}\Big(V+(2d+1)^{k-1}(U+V)+(2kd)^{k-1}k^k\big(km+kmV\big)\Big)\le \gamma^{c_1k}
\]
for an absolute constant $c_1$ (every factor is $\gamma^{O(k)}$, with the exponent of $k$ coming from $(2d+1)^{k-1}$, $(2kd)^{k-1}k^k$ and $\gamma^{6k+5}$).

\emph{Recursive calls.} Each $\psi$ at level $t<h$ has at most $(md)^{|S|}\le(md)^k$ refinements $\psi'$, since each box $\psi(s)$ has $m$ child stripes with at most $d$ dense boxes each, and each $\psi'$ generates at most $k$ calls. The number of immediate recursive calls of one call is therefore at most
\[
\Gamma\le \gamma^{6k+5}\cdot(2kd)^{k-1}k^k\cdot(md)^k\cdot k\le \gamma^{c_1k}
\]
after enlarging $c_1$. Every recursive call is on an instance with strictly fewer legs, so the recursion tree has depth at most $k-1$ and at most $\sum_{i=0}^{k-1}\Gamma^i\le 2\Gamma^{k-1}$ nodes. The total number of queries of Step~4 of Algorithm~\ref{alg:tester} is at most $2q\Gamma^{k-1}\le 2\gamma^{c_1k^2}$.

Adding the probes and Steps~1--2 of Algorithm~\ref{alg:tester}, the total is at most $\gamma^{c_0k^2}$ for $c_0=c_1+1$, say. The bound uses $\calE$ only through the list lengths $|\Rows_t|,|\Cols_t|\le d$, the number of levels $h$ and the sample sizes, all of which the algorithm can verify as it proceeds; Step~5 of Algorithm~\ref{alg:tester} enforces the same bound off $\calE$.
\end{proof}

This proves the query bound of Theorem~\ref{thm:main}, namely $\min\{n,\gamma^{c_0k^2}\}$ with $\gamma=k\kap\log n/\eps$. We have made no attempt to optimize the exponent; the dominant contributions are the $(2kd)^{k-1}$ leg mappings around an anchor and the $(md)^k$ refinements at a split, each raised to the recursion depth $k-1$.

\section{AI Disclosure}
The main ideas and definitions underlying this paper are taken from~\cite{NV24}, which was refined to its current form by OpenAI's Sol 6.1 model. The authors also used the model to produce an initial draft of the paper, following the notation and terminology of~\cite{NV24}. Subsequently, Claude Fable 5.1 was used to polish the exposition. The authors further revised the manuscript and added explanatory material to help readers understand the ideas and arguments. The authors have verified the correctness of the proofs, stand by the claims made in the paper, and take full responsibility for its contents.

\bibliographystyle{alpha}
\bibliography{references}

\end{document}